\documentclass[11pt,a4paper]{article}
\usepackage{jheppub}
\usepackage[T1]{fontenc}
\usepackage{slashed}
\usepackage{bbm}
\usepackage{mathrsfs}
\usepackage{empheq}
\usepackage{feynmp-auto}
\usepackage{shuffle}
\usepackage{float}
\usepackage[multiple]{footmisc}
\usepackage[compat=1.1.0]{tikz-feynman}

\newcommand{\cA}{\mathcal{A}}

\newcommand{\cO}{\mathcal{O}}
\newcommand{\cL}{\mathcal{L}}
\newcommand{\cR}{\mathcal{R}}
\newcommand{\cP}{\mathfrak{P}}
\newcommand{\Ba}{\boldsymbol{a}}
\newcommand{\Bb}{\boldsymbol{b}}
\newcommand{\Mx}{\mathbbm{x}}
\newcommand{\My}{\mathbbm{y}}
\newcommand{\sA}{\mathscr{A}}
\newcommand{\sB}{\mathscr{B}}

\newcommand{\cK}{K}
\newcommand{\cM}{M}

\newcommand{\cS}{S}

\title{All-Multiplicity Single-Minus\\ Compton Amplitudes for Spinning Matter}

\author{Raikhik Das}

\affiliation{The Higgs Centre for Theoretical Physics, James Clerk Maxwell Building,\\
The University of Edinburgh,\\
Peter Guthrie Tait Road, King's Buildings,\\
Edinburgh EH9 3FD, United Kingdom}

\emailAdd{R.Das-4@sms.ed.ac.uk}

\abstract{An $(n+2)$-point Compton amplitude has $n$ massless (gluon/photon/graviton) external legs and two massive external legs with the same mass. The structure of all-plus Yang--Mills Compton amplitudes is known at tree level. We present a general form of tree-level all-multiplicity single-minus spin-exponentiated Compton amplitudes without any unphysical spurious poles in the spinor-helicity formalism. This result is valid for massive spin $s \leq 1$ in gauge theory and $s \leq 2$ in gravity. We use massless-massless BCFW shifts to calculate the Compton amplitudes in Yang--Mills theory. Then we perform a sum over permutations of the gluon legs of the Yang--Mills Compton amplitudes to get the QED Compton amplitudes. We also use the KLT double copy formalism to get the Compton amplitudes in gravity from the Yang--Mills Compton amplitudes. We further derive the Compton amplitudes in the aforementioned helicity sectors with exponentiated soft factors that encode the information about the massive spin in gauge theory and gravity. This exponentiated soft factor encodes the infinite-spin limit in gauge theory, whereas we constrain the calculation in the gravity case to finite-multipole projection.}


\begin{document}

\maketitle

\newpage

\section{Introduction}\label{sec_introduction}

Scattering amplitudes involving massive spinning particles provide a useful bridge between on-shell methods, classical observables, and compact descriptions of interactions with arbitrary spin. Compton amplitudes are among the simplest nontrivial examples which contain a massive line interacting with several massless gauge bosons or gravitons, and therefore encode soft, collinear, Regge and classical physics in the appropriate limits.

In this paper, we mainly focus on all-multiplicity single-minus Compton amplitudes in the massive spinor-helicity (MSH) formalism \cite{Arkani-Hamed:2017jhn}. The MSH formalism is a natural generalisation of the massless spinor-helicity formalism in $4$ dimensions \cite{Mangano:1990by, Dixon:1996wi, Xu:1986xb}. The MSH formalism has paved new avenues for amplitude calculations involving massive particles. This formalism can be combined with modern on-shell methods (e.g. on-shell recursion, generalised unitarity, etc.), making gauge and gravity calculations more compact and efficient relative to their traditional counterpart, which uses Feynman diagrams and rules.

Compton amplitudes involving spinning matter have been extensively studied in QCD, QED, and classical gravitational scattering using a variety of complementary approaches, including on-shell recursion relations \cite{Aoude:2020onz, Ballav:2020ese, Ballav:2021ahg, Haddad:2023ylx, Ema:2025qgd, Das:2026cae}, covariant bootstrap methods \cite{Vazquez-Holm:2025ztz, Bjerrum-Bohr:2023iey}, string-theoretic constructions \cite{Azevedo:2024rrf}, and approaches based on massive higher-spin gauge symmetry \cite{Cangemi:2022bew, Cangemi:2023bpe, Cangemi:2023ysz}.

The all-multiplicity all-plus Compton amplitudes have been extensively studied in self-dual theory \cite{Ochirov:2022nqz, Lazopoulos:2021mna, Boels:2008ef, Ferrario:2006np, Chalmers:1997ui} and using recursive relations. Refs.~\cite{Aoude:2020onz, Ochirov:2018uyq, Ballav:2021ahg} use massive-massless Britto-Cachazo-Feng-Witten (BCFW) recursion relations, pointing towards the extremely simple form of the all-plus Compton amplitude, where the scalar part completely factorises from the spin structure in a way that the amplitude is valid for general massive spin. Refs.~ \cite{Schwinn:2006ca, Schwinn:2007ee, Forde:2005ue, Ochirov:2018uyq, Ballav:2021ahg} have also presented the all-multiplicity single-minus Yang--Mills Compton amplitudes with special orderings of the gluon legs and massive spin $s=0,1/2,1$; but these amplitudes contained unphysical spurious singularities and do not accommodate arbitrary massive spins.

The general form of spinning Compton amplitudes in gauge theory and gravity is as follows: $A^{(s)} = \sum_{\{j\}} A^{(0)}_j \ Z_{j}^{2s}$, where $A^{(s)}$ is the Compton amplitude with massive spin $s$, and $A^{(0)}_j$ are the spin-independent contributions and $Z_j$ are the spin structures. But the $A^{(0)}_j$ in most cases contain unphysical spurious singularities, and the cancellation of these spurious poles is non-trivial. Such a form of the amplitudes has already been seen at the three- and four-point level \cite{Arkani-Hamed:2017jhn, Chiodaroli:2021eug, Chung:2018kqs, Das:2026cae}, as well as at the five-point level \cite{Das:2026cae}, with minimal coupling.

In this paper, we extend the calculation of five-point Compton amplitudes in ref.~\cite{Das:2026cae} to all multiplicities, focusing mainly on the spinning matter. Our central results are forms of all-multiplicity single-minus Compton amplitudes with minimal coupling in gauge and gravity theories that are manifestly free of spurious singularities. We also re-derive the formula for the all-plus Compton amplitude in Yang--Mills using massless-massless BCFW shift. \footnote{One can also obtain the all-minus and single-plus Compton amplitudes by using parity conjugation: $\langle A B \rangle \leftrightarrow [ B A ]$, starting from the all-plus and single-minus Compton amplitudes, respectively.}

We present an elegant form of the all-multiplicity single-minus result for general colour orderings of the gluons with adjacent massive legs. We use massless-massless BCFW shifts to calculate the YM Compton amplitudes. We also use generalised Bern-Carrasco-Johansson (BCJ) \cite{Chen:2011jxa} relations and the permutation-sum method \cite{Mangano:1990by, Bern:2001df, Bern:2005ji, Lazopoulos:2021mna, Das:2026cae} to calculate the all-plus and single-minus QED Compton amplitudes utilising the YM Compton amplitudes. We also use Kleiss-Kuijf (KK) relations \cite{Kleiss:1988ne}, generalised BCJ relations \cite{Bern:2008qj, Bjerrum-Bohr:2009ulz, Feng:2010my, delaCruz:2015dpa,Chen:2011jxa} and Kawai-Lewellen-Tye (KLT) double copy relations \cite{Kawai:1985xq, Bjerrum-Bohr:2004vlu, Bjerrum-Bohr:2010mia, Bjerrum-Bohr:2016axv, Cao:2021dcd} to calculate the all-plus and single-minus graviton Compton amplitudes. The Compton amplitudes calculated in this paper are manifestly free of unphysical spurious singularities and valid for massive spin $s \leq 1$ in gauge theories and $s \leq 2$ in gravity.

The spin dependence of the Compton amplitudes can be classically exponentiated while keeping the rest of the quantum amplitude unchanged in the \textit{on-shell heavy particle effective theory} (on-shell HPET) formalism \cite{Aoude:2020onz}. We also present the all-plus and single-minus Compton amplitudes in this formalism. In the heavy-mass limit, these amplitudes give classical amplitudes \cite{Bjerrum-Bohr:2023jau, Bjerrum-Bohr:2023iey, Vazquez-Holm:2025ztz} at different spin orders in gauge and gravity theories. This method can produce classical amplitudes in QED up to quadratic spin order and in gravity up to quartic spin order, ultimately serving our goal of studying classical $\sqrt{\mathrm{Kerr}}$ and $\mathrm{Kerr}$ scattering.

The paper is organised as follows. In sec.~\ref{sec_main_results}, we present the main results of this paper. In sec.~\ref{sec_all_plus_YM_Compton}, we prove the all-plus Yang--Mills Compton amplitude by induction using a massless-massless BCFW shift. In sec.~\ref{sec_single_minus_YM_Compton}, we adopt a mix of recursive and non-recursive strategies for the single-minus sector, treating the negative-helicity leg at different positions. Then, we go through the calculation of QED Compton amplitudes using the permutation-sum in sec.~\ref{QED_Compton_amplitudes} and graviton Compton amplitudes using KLT relations in sec.~\ref{GR_Compton_amplitudes}. In sec.~\ref{sec_classical_Compton}, we present the Compton amplitudes in the on-shell HPET formalism. We take the infinite-spin limit for gauge theory amplitudes and the all-plus graviton Compton amplitude. But for the single-minus graviton Compton amplitude, we first form the double copy, then present the corresponding amplitude which is valid up to quartic order in classical spin. Then, we conclude our paper in sec.~\ref{sec_conclusion} before moving on to the appendices. Appendix~\ref{app_3and4pt_Compton} presents the form of three- and four-point YM Compton amplitudes, which agree with the general form mentioned in sec.~\ref{sec_main_results}. Appendix~\ref{app_bcfw_proof_edge_cases} gives an alternative BCFW proof of a few of the edge cases, which will be discussed in sec.~\ref{subsec_case_3} and \ref{subsec_case_4}. In appendix~\ref{app_BCJ}, we discuss the BCJ relations and our chosen minimal BCJ basis, which we use in the calculation of QED and graviton Compton amplitudes in sec.~\ref{QED_Compton_amplitudes}--~\ref{GR_Compton_amplitudes}.

\section{Central Results}\label{sec_main_results}

In this section, we present the single-minus YM Compton amplitudes, along with a brief review of their all-plus counterpart. We follow the same conventions as ref.~\cite{Das:2026cae}. We now state the notation and the main formulae of this paper. All momenta are taken to be outgoing. The massive legs are denoted by bold labels $\Ba$ and $\Bb$, while the massless legs are ordered as $1,\ldots,n$.

The following definitions collect the momentum invariants and spinor strings that appear repeatedly in the all-multiplicity expressions.
\begin{align}
    & X_{u, v} =  \left\{\begin{aligned}
            & \prod_{r=u}^{v} \left( \slashed{p}_{a12 \ldots r} \,\slashed{p}_{r+1} + \tau_{a12 \ldots r} \right) \, \text{if } v \geq u , \\
            & 1 \, \text{if } v < u ;
        \end{aligned} \right. \nonumber\\*[0.6ex]
    & H_n^{(j)} = \left([ 1| X_{1,j-2} \slashed{p}_{a1\ldots j} |j \rangle \right)^{1-\delta_{1j}} \,\left(\langle j | \slashed{p}_{a1\ldots j} X_{j, n-2} | n ] \right)^{1-\delta_{nj}} (-1)^{\delta_{nj}} \quad \text{for } \,1 \leq j \leq n ;  \nonumber\\*[0.6ex]
    & Q_n  = \left\{ \begin{aligned}
        & -\frac{1}{x^-} = \frac{x^+}{m^2} \quad \text{if } n = 1 ,\\
        & [1 |X_{1, n-2} | n] \quad \text{if } n > 1 ;
    \end{aligned} \right. \nonumber\\*[0.6ex]
    & D_n  = \left\{\begin{aligned}
        & 1 \quad \text{if } n = 1 ,\\
        & \left( \prod_{k=1}^{n-1} \tau_{a12 \ldots k} \right) \,\left( \prod_{l = 1} ^{n-1} \langle \,l \,l+1 \,\rangle \right) \quad \text{if } n > 1;
    \end{aligned} \right.\label{eq_Convenient_variables}
\end{align}
where $\slashed{p} = \gamma^\mu p_{\mu} \ $, $p_{x_1 x_2 \ldots x_n} = \sum_{f=1}^{n} p_{x_f} \ $, $s_{x_1 x_2 \ldots x_n} = p_{x_1 x_2 \ldots x_n}^2 \ $ and $\tau_{x_1 x_2 \ldots x_n} = s_{x_1 x_2 \ldots x_n} - \left( \sum_{f=1}^{n} p_{x_f}^2 \right) \ $. We often encounter massive channels with one massive momentum, say $p_a$, and all other null momenta. In such a case, 
\[\tau_{a y_1 y_2 \ldots y_n} = s_{a y_1 y_2 \ldots y_n} - m^2 , \,\text{where } p_a^2 = m^2 . \]

\paragraph{Single-Minus YM Compton Amplitudes}

\begin{align}
    \boxed{\begin{aligned}
    & A[\Ba^s, 1^+ , \ldots , j^- , \ldots , n^+ , \Bb^s] \\
    &=  A[\Ba^0, 1^+ , \ldots , j^- , \ldots , n^+ , \Bb^0] \,\left( \frac{\langle \boldsymbol{ab} \rangle}{m} \right)^{2s}  \\
    & \qquad - i \,\sum_{x=1}^{2s} \begin{pmatrix}
        2s \\
        x
    \end{pmatrix} m^{-2s} \frac{\left( H_n^{(j)} \right)^{2 - x} \,Q_n^{x - 1}}{D_n} \,\langle \boldsymbol{ab} \rangle^{2s - x} \,(\langle \Ba j \rangle \langle \Bb j \rangle)^x
    \end{aligned}} , \label{eq_single_minus_general_result}
\end{align}
where $n \geq 1$, and $Q_n$, $H_{n}^{(j)}$ and $D_n$ are defined in eq.~\eqref{eq_Convenient_variables}. This amplitude is valid for massive spin $s \leq 1$.

\paragraph{All-Plus YM Compton Amplitudes}

The all-plus Yang--Mills Compton amplitudes take a simpler spin-exponentiated form which agrees with massive spin $s = 1/2$ and $1$ results in ref.~\cite{Ochirov:2018uyq} and ref.~\cite{Ballav:2021ahg}, respectively. The spin-independent part, i.e. the scalar Compton amplitude, factorises, and the entire spin dependence is captured by the spin structure ${\langle \boldsymbol{a b} \rangle}/{m}$ with the exponent $2s$. 

\begin{equation}
    A[\Ba^s, 1^+ , 2^+ , \ldots , n^+ , \Bb^s] = A[\Ba^0, 1^+ , 2^+ , \ldots , n^+ , \Bb^0] \,\left( \frac{\langle \boldsymbol{ab} \rangle}{m} \right)^{2s} , \label{eq_all_plus_Compton_amplitude}
\end{equation}
where
\[ A[\Ba^0, 1^+ , 2^+ , \ldots , n^+ , \Bb^0] = i \,\frac{ m^2 \,Q_n}{D_n} \quad \text{ for } n \geq 1 . \]

The amplitude in eq.~\eqref{eq_all_plus_Compton_amplitude} is valid for general massive spin $s$.

\paragraph{YM Compton Amplitudes with Exponentiated Soft Factors}
Now, we present the single-minus and all-plus YM Compton amplitudes in the on-shell HPET formalism using the ring-radius vector $\mathfrak{a}^\mu = S^\mu / {\bar{m}}$, where $S^\mu$ is the spin vector\footnote{$\Ba$ is a massive particle label, whereas $\mathfrak{a}$ is the ring-radius vector.}. 

\subparagraph{Single-Minus Case} 
The single-minus on-shell HPET amplitude exhibits the following classical-spin exponentiated structure:
\begin{align}
    \boxed{\begin{aligned}
        & A_{HPET}[\Ba, 1^+, \ldots , j^- , \ldots , n^+, \Bb] \\
    &=  e^{p_{12\ldots n} \cdot \mathfrak{a}} \left(A[\Ba^0, 1^+, \ldots , j^- , \ldots , n^+, \Bb^0] \,- i \,\frac{\left(H_n^{(j)}\right)^2}{D_n \,Q_n}  \left(e^{ w_{(j)} \cdot \mathfrak{a}} - 1 \right) \right)
    \end{aligned}} ,
\end{align}
\begin{flalign*}
    \text{where} \quad j \in \{1,2, \ldots, n\} \,\text{ and } \,w_{(j)}^\mu = \frac{Q_n}{H_n^{(j)}} \langle j | \slashed{p} \gamma^\mu | j\rangle . &&
\end{flalign*}

\subparagraph{All-Plus Case}
Relative to the single-minus case, the all-plus on-shell HPET amplitude has a simpler structure:
\begin{equation}
    A_{HPET}[\Ba, 1^+, \ldots , n^+, \Bb] = A[\Ba^0, 1^+, \ldots , n^+, \Bb^0] \,e^{p_{12\ldots n} \cdot \mathfrak{a}} ,
\end{equation}
\begin{flalign*}
    \text{where} \qquad A[\Ba^0, 1^+, \ldots , n^+, \Bb^0] = i \,\frac{m^2 \,Q_n}{D_n} . &&
\end{flalign*}

The massive spin information is encoded in the classical exponentiated soft factor. But we keep the rest of the amplitude quantum exact. Therefore, these features are carried over to the QED and graviton Compton amplitudes if calculated utilising these on-shell HPET YM Compton amplitudes. It is straightforward to take the heavy-mass limit of these amplitudes, which leads to the classical Compton amplitudes in QED and gravity.

\section{All-Plus Yang--Mills Compton Amplitude}\label{sec_all_plus_YM_Compton}
We begin with the all-plus sector because it displays the basic recursive pattern in its simplest form. We prove eq.~\eqref{eq_all_plus_Compton_amplitude} by induction on the number of positive-helicity gluons. The base case is supplied by the known five-point Compton amplitude, and the inductive step uses $[n,n+1\rangle$ shift. Ref.~\cite{Ochirov:2018uyq} uses this shift for calculating the all-plus Compton amplitude with quarks, whereas ref.~\cite{Ballav:2021ahg} uses massive-massless BCFW shift to calculate the all-plus Compton amplitude with vector bosons. Here, we keep the massive spin arbitrary.

Following ref.~\cite{Das:2026cae}, we observe that the five-point all-plus Compton amplitude in Yang--Mills theory is
\begin{equation}
    A[\Ba^s, 1^+ , 2^+ , 3^+ , \Bb^s] = i \,\frac{m^2 \,[1 | \slashed{\Ba} \slashed{p}_{123} | 3]}{\tau_{a1} \, \tau_{a12} \, \langle 12 \rangle \, \langle 2 3 \rangle } \,\left(\frac{\langle \boldsymbol{a b} \rangle}{m}\right)^{2s} = i \,\frac{m^2 \,Q_3}{D_3} \,\left(\frac{\langle \boldsymbol{a b} \rangle}{m}\right)^{2s} .
\end{equation}

Assuming eq.~\eqref{eq_all_plus_Compton_amplitude} is true for $n$ gluons, we have to prove that eq.~\eqref{eq_all_plus_Compton_amplitude} holds for $(n+1)$ gluons. For this purpose, we perform a $[ n, n+1 \rangle$ BCFW shift. Under $[ n, n+1 \rangle$ shift, we initially obtain two BCFW channels:
\begin{align}
    &\nonumber A[\Ba^s, 1^+ , \ldots , n^+ , (n+1)^+ , \Bb^s] \\*
    &=   A[\Ba^s, 1^+ , \ldots , \widehat{n}^+  | \, \widehat{(n+1)}^+ , \Bb^s] + A[\widehat{(n+1)}^+ , \Bb^s , \Ba^s, 1^+ , \ldots , (n-2)^+  | \, (n-1)^+ , \widehat{n}^+ ] . \label{eq_all_plus_BCFW_channels}
\end{align}
On closer inspection, the second term has zero contribution because anti-MHV kinematics
\[\langle n-1 \,\hat{n} \rangle = 0 ,\]
for the sub-amplitude in the second channel in eq.~\eqref{eq_all_plus_BCFW_channels} does not produce any poles. Therefore, only the first term in eq.~\eqref{eq_all_plus_BCFW_channels} contributes to the amplitude.
\begin{align}
    &\nonumber A[\Ba^s, 1^+ , \ldots , n^+ , (n+1)^+ , \Bb^s] \\*
    &= \nonumber  A[\Ba^s, 1^+ , \ldots , \widehat{n}^+ | \,\widehat{(n+1)}^+ , \Bb^s]\\
    &=  A[\Ba^s, 1^+ , \ldots , \widehat{n}^+ , \widehat{\boldsymbol{P}}^s ] \,\frac{i}{\tau_{a1 \ldots n}} \,A[-\widehat{\boldsymbol{P}}^s , \widehat{(n+1)}^+ , \Bb^s] . \label{eq_all_plus_BCFW_channel_1}
\end{align}
In the BCFW channel in eq.~\eqref{eq_all_plus_BCFW_channel_1}, 
\[\tau_{a1 \ldots \widehat{n}} = 0 \implies \tau_{a1 \ldots n} + z \,\langle n | \slashed{p}_{a1 \ldots n-1} | n+1]= 0 \implies z = - \frac{\tau_{a1 \ldots n}}{\langle n | \slashed{p}_{a1 \ldots n-1} | n+1]} .\]

\begin{flalign*}
\text{Therefore, } \qquad &\nonumber | \widehat{n} ] = | n ] - \frac{\tau_{a1 \ldots n}}{\langle n | \slashed{p}_{a1 \ldots n-1} | n+1]} \,|n+1] = \frac{\left( \slashed{p}_{n} \slashed{p}_{a1 \ldots n-1} - \tau_{a1 \ldots n}\right) |n+1]}{\langle n | \slashed{p}_{a1 \ldots n-1} | n+1]} && \\*
    \implies & | \widehat{n} ] = - \frac{\left(\slashed{p}_{a1 \ldots n-1} \slashed{p}_{n} + \tau_{a12 \ldots (n-1)} \right)|n+1]}{\langle n | \slashed{p}_{a1 \ldots n-1} | n+1]} . &&
\end{flalign*}
Using the expression for $|\widehat{n}]$ in eq.~\eqref{eq_all_plus_BCFW_channel_1}, we get:
\begin{align}
    &\nonumber A[\Ba^s, 1^+ , \ldots , n^+ , (n+1)^+ , \Bb^s] \\*
    &= \nonumber i \,\frac{m^2 \,[1 | X_{1,n-2} | \widehat{n}]}{D_n} \left( \frac{\langle \Ba \hat{\boldsymbol{P}}^I \rangle }{m} \right)^{2s} \,\frac{i}{\tau_{a1 \ldots n}} \,i \,\frac{\langle n | -\hat{\boldsymbol{P}} | \widehat{n+1} ]}{\langle n \,\widehat{n+1} \rangle} \left( \frac{\langle -\hat{\boldsymbol{P}}_I \Bb\rangle}{m} \right)^{2s} \\
    &=  i \,\frac{m^2 \,Q_{n+1}}{D_{n+1}} \left( \frac{\langle \boldsymbol{a b} \rangle }{m} \right)^{2s} .
\end{align}
Hence, the relation in eq.~\eqref{eq_all_plus_Compton_amplitude} holds true for $(n+1)$ gluons, assuming it holds true for $n$ gluons. Therefore, we conclude that the form of the all-plus Compton amplitude presented in eq.~\eqref{eq_all_plus_Compton_amplitude} is indeed true for $n \geq 3$. We also show in app.~\ref{app_3and4pt_Compton} that the all-plus cases with $n=1,2$ follow the same structure in eq.~\eqref{eq_all_plus_Compton_amplitude}. Thus, the proof for the relation in eq.~\eqref{eq_all_plus_Compton_amplitude} is completed for $n \geq 1$.

\section{Single-Minus Yang--Mills Compton Amplitude}\label{sec_single_minus_YM_Compton}

We now turn to the single-minus sector of the YM Compton amplitudes. The position of the negative-helicity gluon matters in an ordered amplitude, so we first prove the formula with the negative-helicity leg at the first position, then with it at the second position. Next, we use reflection identities (and BCFW recursion in app.~\ref{app_bcfw_proof_edge_cases} as an alternative proof) to prove the formula with the negative-helicity leg at $(n-1)^{th}$ and then at $n^{th}$ position. Finally, we prove the formula with the negative-helicity leg at the mid positions. In each case, the spin-dependent part of the recursion follows the same pattern: the scalar amplitude factorises as usual, while the massive spin dependence reorganises into the binomial sum appearing in eq.~\eqref{eq_single_minus_general_result}. In this section, we will explicitly prove eq.~\eqref{eq_single_minus_general_result} for $n \geq 3$. To complete the proof for $n \geq 1$, we show in app.~\ref{app_3and4pt_Compton} that the single-minus amplitudes for $n = 1,2$ also follow the general form of single-minus Compton amplitudes in eq.~\eqref{eq_single_minus_general_result}.

For reference, we spell out the explicit forms of edge cases: $j \in \{ 1, 2, n-1, n \}$ for $n \geq 3$, along with the middle cases: $3 \leq j \leq n-2$ for $n \geq 5$. These forms are algebraically equivalent to the compact result in eq.~\eqref{eq_single_minus_general_result}, but make the endpoint behaviour of the products transparent.

\subparagraph{Case: $j=1$}
\begin{align}
    \nonumber& A[\Ba^s, 1^- , 2^+ , \ldots , n^+ , \Bb^s] \\*
    &= \nonumber A[\Ba^0, 1^- , 2^+ , \ldots , n^+ , \Bb^0] \,\left( \frac{\langle \boldsymbol{ab} \rangle}{m} \right)^{2s}  \\*
    & \qquad- i \,\sum_{x=1}^{2s} \begin{pmatrix}
        2s \\
        x
    \end{pmatrix} m^{-2s} \frac{\langle 1 | \slashed{p}_{a1} X_{1, n-2} | n ]^{2 - x} \,[1 |X_{1, n-2} | n]^{x - 1}}{\left( \prod_{k=1}^{n-1} \tau_{a12 \ldots k} \right) \,\left( \prod_{l = 1} ^{n-1} \langle \,l \,l+1 \,\rangle \right)} \,\langle \boldsymbol{ab} \rangle^{2s - x} \,(\langle \Ba 1 \rangle \langle \Bb 1 \rangle)^x . \label{eq_single_minus_position_1}
\end{align}

\subparagraph{Case: $j=2$}
\begin{align}
    \nonumber& A[\Ba^s, 1^+ , 2^- , 3^+ , \ldots , n^+ , \Bb^s] \\*
    &= \nonumber A[\Ba^0, 1^+ , 2^- , 3^+ , \ldots , n^+ , \Bb^0] \,\left( \frac{\langle \boldsymbol{ab} \rangle}{m} \right)^{2s}  \\*
    & \qquad- i \,\sum_{x=1}^{2s} \begin{pmatrix}
        2s \\
        x
    \end{pmatrix} m^{-2s} \frac{ \left( [ 1| \slashed{p}_{a12} |2 \rangle \,\langle 2 | \slashed{p}_{a12} X_{2, n-2} | n ] \right)^{2 - x} \,[1 |X_{1, n-2} | n]^{x - 1}}{\left( \prod_{k=1}^{n-1} \tau_{a12 \ldots k} \right) \,\left( \prod_{l = 1} ^{n-1} \langle \,l \,l+1 \,\rangle \right)} \nonumber\\*
    & \hspace{3cm}  \times \langle \boldsymbol{ab} \rangle^{2s - x} \,(\langle \Ba 2 \rangle \langle \Bb 2 \rangle)^x . \label{eq_single_minus_position_2}
\end{align}

\subparagraph{Case: $3 \leq j \leq n-2$}
\begin{align}
    \nonumber& A[\Ba^s, 1^+ , \ldots , j^- , \ldots , n^+ , \Bb^s] \\*
    &= \nonumber A[\Ba^0, 1^+ , \ldots , j^- , \ldots , n^+ , \Bb^0] \,\left( \frac{\langle \boldsymbol{ab} \rangle}{m} \right)^{2s}  \\*
    &\nonumber \qquad- i \,\sum_{x=1}^{2s} \begin{pmatrix}
        2s \\
        x
    \end{pmatrix} m^{-2s} \frac{ \left( [ 1| X_{1,j-2} \slashed{p}_{a1\ldots j} |j \rangle \,\langle j | \slashed{p}_{a1\ldots j} X_{j, n-2} | n ] \right)^{2 - x} \,[1 |X_{1, n-2} | n]^{x - 1}}{\left( \prod_{k=1}^{n-1} \tau_{a12 \ldots k} \right) \,\left( \prod_{l = 1} ^{n-1} \langle \,l \,l+1 \,\rangle \right)} \\*[0.6em]
    &\hspace{3cm}  \times \langle \boldsymbol{ab} \rangle^{2s - x} \,(\langle \Ba j \rangle \langle \Bb j \rangle)^x . \label{eq_single_minus_position_j}
\end{align}

\subparagraph{Case: $j=n-1$}
\begin{align}
    \nonumber& A[\Ba^s, 1^+ , \ldots , (n-1)^- , n^+ , \Bb^s] \\*
    &= \nonumber A[\Ba^0, 1^+ , \ldots , (n-1)^- , n^+ , \Bb^0] \,\left( \frac{\langle \boldsymbol{ab} \rangle}{m} \right)^{2s}  \\*
    &\nonumber \quad- i \,\sum_{x=1}^{2s} \begin{pmatrix}
        2s \\
        x
    \end{pmatrix} m^{-2s} \frac{ \left( [ 1| X_{1,n-3} \slashed{p}_{a1\ldots (n-1)} |n-1 \rangle \,\langle n-1 | \slashed{p}_{a1\ldots (n-1)} | n ] \right)^{2 - x} \,[1 |X_{1, n-2} | n]^{x - 1}}{\left( \prod_{k=1}^{n-1} \tau_{a12 \ldots k} \right) \,\left( \prod_{l = 1} ^{n-1} \langle \,l \,l+1 \,\rangle \right)} \\*[0.8em]
    &\hspace{3cm}   \times \langle \boldsymbol{ab} \rangle^{2s - x} \,(\langle \Ba \, n-1 \rangle \langle \Bb \, n-1 \rangle)^x . \label{eq_single_minus_position_n-1}
\end{align}

\subparagraph{Case: $j=n$}
\begin{align}
    \nonumber& A[\Ba^s, 1^+ , \ldots , (n-1)^+ , n^- , \Bb^s] \\*
    &= \nonumber A[\Ba^0, 1^+ , \ldots , (n-1)^+ , n^- , \Bb^0] \,\left( \frac{\langle \boldsymbol{ab} \rangle}{m} \right)^{2s}  \\*
    &\nonumber \qquad- i \,\sum_{x=1}^{2s} \begin{pmatrix}
        2s \\
        x
    \end{pmatrix} m^{-2s} \frac{ (-1)^x \,\left( [ 1| X_{1,n-2} \slashed{p}_{a1\ldots n} |n \rangle \right)^{2 - x} \,[1 |X_{1, n-2} | n]^{x - 1}}{\left( \prod_{k=1}^{n-1} \tau_{a12 \ldots k} \right) \,\left( \prod_{l = 1} ^{n-1} \langle \,l \,l+1 \,\rangle \right)} \\*[0.6em]
    &\hspace{3cm}   \times \langle \boldsymbol{ab} \rangle^{2s - x} \,(\langle \Ba \, n \rangle \langle \Bb \, n \rangle)^x . \label{eq_single_minus_position_n}
\end{align}

\subsection{\underline{Case: $j=1$} 
}\label{subsec_case_1}

The first case is an extremely clean inductive proof because the negative-helicity gluon sits next to the massive leg. The base case is the five-point result, and the inductive step again uses a $[n,n+1\rangle$ shift.

We will start with the base case and show that eq.~\eqref{eq_single_minus_position_1} holds for $n=3$. Following ref.~\cite{Das:2026cae},
{\allowdisplaybreaks
\begin{align}
    &\nonumber A[\Ba^s,1^-,2^+,3^+,\Bb^s] \\*
    &= \nonumber A[\Ba^0,1^-,2^+,3^+,\Bb^0] \left( \frac{\langle \boldsymbol{ab} \rangle}{m} \right)^{2s} \\*
    &\nonumber\quad - i\,\sum_{x=1}^{2s} \begin{pmatrix}
        2s \\
        x
    \end{pmatrix} m^{-2s} \frac{\langle 1 | \slashed{\Ba} \slashed{p}_{23} \slashed{\Bb} | 3]^{2-x} [1| \slashed{p}_{23} \slashed{\Bb}|3]^{x-1}}{\tau_{a1}\, \tau_{a12} \, \langle 1 2 \rangle \, \langle 2 3 \rangle} \langle \boldsymbol{ab} \rangle^{2s - x} \,(\langle \Ba 1 \rangle \langle \Bb 1 \rangle)^x \\
    &= \nonumber A[\Ba^0,1^-,2^+,3^+,\Bb^0] \left( \frac{\langle \boldsymbol{ab} \rangle}{m} \right)^{2s} \\*
    &\quad - i\,\sum_{x=1}^{2s} \begin{pmatrix}
        2s \\
        x
    \end{pmatrix} m^{-2s} \frac{\langle 1 | \slashed{p}_{a1} \left( \slashed{p}_{a1} \slashed{p}_2 + \tau_{a1} \right) | 3]^{2-x} [1| \left( \slashed{p}_{a1} \slashed{p}_2 + \tau_{a1} \right) |3]^{x-1}}{\tau_{a1}\, \tau_{a12} \, \langle 1 2 \rangle \, \langle 2 3 \rangle} \nonumber\\*[0.6em]
    & \hspace{3cm}   \times \langle \boldsymbol{ab} \rangle^{2s - x} \,(\langle \Ba 1 \rangle \langle \Bb 1 \rangle)^x .
\end{align}}
Now that we have verified that eq.~\eqref{eq_single_minus_position_1} holds for $n=3$, we will assume that it also holds for $n$ gluons and prove it holds for $(n+1)$ gluons. We again use $[n,n+1\rangle$ BCFW shift, under which $A[\Ba^s,1^-,2^+,\ldots,n^+,(n+1)^+ , \Bb^s]$ decomposes into three different channels.
\begin{align}
         \nonumber & A[\Ba^s,1^-,2^+,\ldots,n^+,(n+1)^+ , \Bb^s] \\*
    &= \nonumber  A[\Ba^s,1^-,2^+,\ldots,\widehat{n}^+  | \, \widehat{(n+1)}^+,\Bb^s] +  A[\widehat{(n+1)}^+,\Bb^s,\Ba^s\,|\,1^-,2^+,\ldots,\widehat{n}^+] \\*
    & \qquad+  A[\widehat{(n+1)}^+,\Bb^s,\Ba^s,1^-,2^+,\ldots,(n-2)^+ |\,(n-1)^+,\widehat{n}^+] .\label{eq_single_minus_1_neg_Compton}
\end{align}

\paragraph{Channel 1: $A[\Ba^s,1^-,2^+,\ldots,\widehat{n}^+\, | \, \widehat{(n+1)}^+,\Bb^s]$}
The first channel is the recursive channel that propagates the inductive hypothesis. It extends the lower-point result by one positive-helicity gluon and therefore produces the desired $X_{1,n-1}$ factor in the $(n+3)$-point answer.

\begin{figure}[H]
    \centering
    \includegraphics[width=0.70\textwidth]{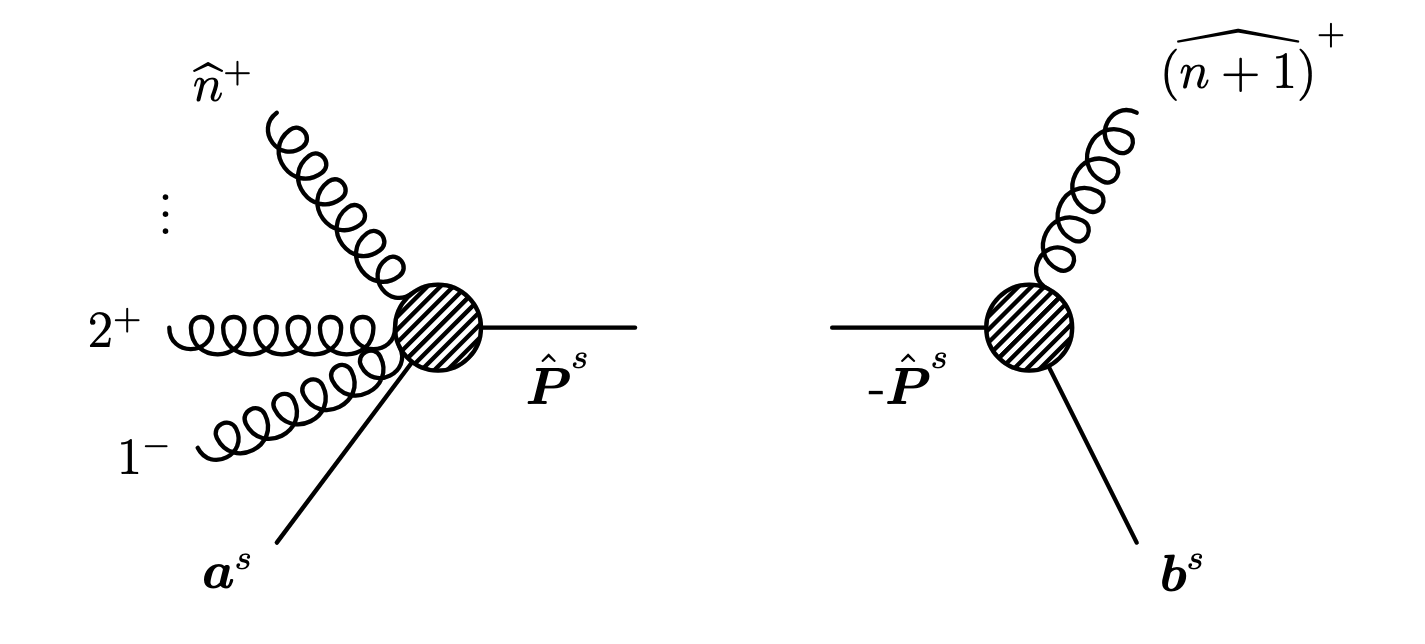}
    \caption{\centering Factorisation channel contributing to 
    $A[\Ba^s,1^-,2^+,\ldots,\widehat{n}^+\, | \, \widehat{(n+1)}^+,\Bb^s]$}
    \label{Channel_1}
\end{figure}

To calculate the contribution from $A[\Ba^s,1^-,2^+,\ldots,\widehat{n}^+\, | \, \widehat{(n+1)}^+,\Bb^s]$, we will first calculate $| \widehat{n}]$, as in the all-plus case. In fig.~\ref{Channel_1},
\begin{align*}
    \tau_{a1 \ldots \widehat{n}}=0 \implies \tau_{a1 \ldots n} + z \,\langle n | \slashed{p}_{a1 \ldots (n-1)}  | n+1 ] = 0 \implies z= - \frac{\tau_{a1 \ldots n}}{\langle n | \slashed{p}_{a1 \ldots (n-1)}  | n+1 ]} .
\end{align*}
\begin{flalign*}
\text{Therefore, }\qquad&\nonumber | \widehat{n} ] = | n ] - \frac{\tau_{a1 \ldots n}}{\langle n | \slashed{p}_{a1 \ldots n-1} | n+1]} \,|n+1] = \frac{\left( \slashed{p}_{n} \slashed{p}_{a1 \ldots n-1} - \tau_{a1 \ldots n}\right) |n+1]}{\langle n | \slashed{p}_{a1 \ldots n-1} | n+1]} &&\\*
    \implies & | \widehat{n} ] = - \frac{\left(\slashed{p}_{a1 \ldots n-1} \slashed{p}_{n} + \tau_{a12 \ldots (n-1)} \right)|n+1]}{\langle n | \slashed{p}_{a1 \ldots n-1} | n+1]} . &&
\end{flalign*}
As expected, $|\widehat n]$ has the same form as in the all-plus case, because we use the same shift and probe the same contributing channel.

{\allowdisplaybreaks
\begin{align}
    \nonumber& A[\Ba^s,1^-,2^+,\ldots,\widehat{n}^+  | \, \widehat{(n+1)}^+,\Bb^s] \\*
    &= \nonumber A[\Ba^s,1^-,2^+,\ldots,\widehat{n}^+,\hat{\boldsymbol{P}}^s]\frac{i}{\tau_{a1 \ldots n}}A[-\hat{\boldsymbol{P}}^s,\widehat{(n+1)}^+,\Bb^s]\\
    &= \nonumber \Bigg(A[\Ba^0,1^-,2^+,\ldots,\widehat{n}^+,\hat{\boldsymbol{P}}^0] \left( \frac{\langle \Ba \hat{\boldsymbol{P}}^I \rangle}{m} \right)^{2s} \\*
    &\nonumber\quad - i \,\sum_{x=1}^{2s} \begin{pmatrix}
        2s \\
        x
    \end{pmatrix} m^{-2s} \frac{\langle 1 | \slashed{p}_{a1} X_{1, n-2} | \widehat{n} ]^{2 - x} \,[1 |X_{1, n-2} | \widehat{n}]^{x - 1}}{\left( \prod_{k=1}^{n-1} \tau_{a12 \ldots k} \right) \,\left( \prod_{l = 1} ^{n-1} \langle \,l \,l+1 \,\rangle \right)} \,\langle \Ba \hat{\boldsymbol{P}}^I \rangle^{2s - x} \,(\langle \Ba 1 \rangle \langle \hat{\boldsymbol{P}}^I 1 \rangle)^x \Bigg) \\*
    &\nonumber \quad \times \,\frac{i}{\tau_{a1 \ldots n}} \,i \,\frac{\langle n | -\hat{\boldsymbol{P}} | n+1 ]}{\langle n \,\widehat{n+1} \rangle} \left( \frac{\langle -\hat{\boldsymbol{P}}_I  \Bb\rangle}{m} \right)^{2s} \\
    &= \nonumber A[\Ba^0,1^-,2^+,\ldots,\widehat{n}^+,\hat{\boldsymbol{P}}^0] \,\frac{i}{\tau_{a1 \ldots n}} \,i \frac{\langle n | \slashed{p}_{a12 \ldots \widehat{n}} | n+1 ]}{\langle n \,\widehat{n+1} \rangle} \left( \frac{\langle \boldsymbol{ab} \rangle}{m} \right)^{2s} \\*
    &\nonumber \quad - i \,\sum_{x=1}^{2s} \begin{pmatrix}
        2s \\
        x
    \end{pmatrix} m^{-2s} \frac{\langle 1 | \slashed{p}_{a1} X_{1, n-1} | n+1 ]^{2 - x} \,[1 |X_{1, n-1} | n+1]^{x - 1}}{\left( \prod_{k=1}^{n} \tau_{a12 \ldots k} \right) \,\left( \prod_{l = 1} ^{n} \langle \,l \,l+1 \,\rangle \right)} \,\langle \Ba \Bb \rangle^{2s - x} \,(\langle \Ba 1 \rangle \langle \Bb 1 \rangle)^x \\
    &= \nonumber A[\Ba^0,1^-,2^+,\ldots,\widehat{n}^+  | \, \widehat{(n+1)}^+,\Bb^0] \left( \frac{\langle \boldsymbol{ab} \rangle}{m} \right)^{2s} \\*
    & \quad - i \,\sum_{x=1}^{2s} \begin{pmatrix}
        2s \\
        x
    \end{pmatrix} m^{-2s} \frac{\langle 1 | \slashed{p}_{a1} X_{1, n-1} | n+1 ]^{2 - x} \,[1 |X_{1, n-1} | n+1]^{x - 1}}{\left( \prod_{k=1}^{n} \tau_{a12 \ldots k} \right) \,\left( \prod_{l = 1} ^{n} \langle \,l \,l+1 \,\rangle \right)} \,\langle \Ba \Bb \rangle^{2s - x} \,(\langle \Ba 1 \rangle \langle \Bb 1 \rangle)^x . \label{eq_single_minus_position_1_channel_1}
\end{align}
}

\paragraph{Channel 2: $A[\widehat{(n+1)}^+,\Bb^s,\Ba^s\,|\,1^-,2^+,\ldots,\widehat{n}^+]$}
The second channel factorises into a spin-independent part and a spin-dependent part, the latter being
\[\left( \frac{\langle \boldsymbol{a b} \rangle}{m} \right)^{2s} .\]
It therefore combines with the scalar part of the first channel to reconstruct the scalar single-minus Compton amplitude at the next multiplicity.

Following fig.~\ref{Channel_2}, we get:
{\allowdisplaybreaks
\begin{align}
    \nonumber& A[\widehat{(n+1)}^+,\Bb^s,\Ba^s\,|\,1^-,2^+,\ldots,\widehat{n}^+] \\*
    &=\nonumber\; A[\Ba^s,\hat{P}^+,\widehat{(n+1)}^+,\Bb^s]\frac{i}{s_{12\cdots n}}A[-\hat{P}^-,1^-,2^+,\ldots,\widehat{n}^+]\\
    &=\; A[\widehat{(n+1)}^+,\Bb^0,\Ba^0\,|\,1^-,2^+,\ldots,\widehat{n}^+] \left( \frac{\langle \boldsymbol{ab} \rangle}{m} \right)^{2s}\label{eq_single_minus_position_1_channel_2}
\end{align}
}

\begin{figure}[H]
    \centering
    \includegraphics[width=0.70\textwidth]{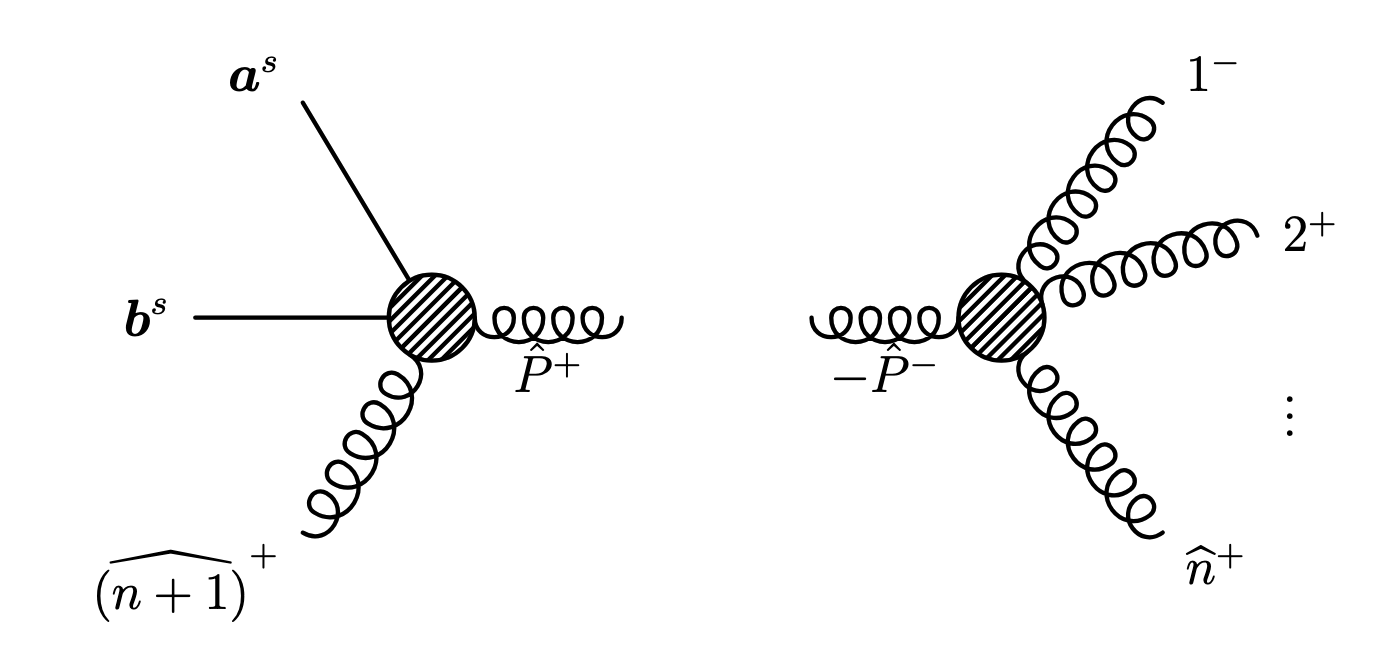}
    \caption{\centering Factorisation channel contributing to $A[\widehat{(n+1)}^+,\Bb^s,\Ba^s\,|\,1^-,2^+,\ldots,\widehat{n}^+]$}
    \label{Channel_2}
\end{figure}

\paragraph{Channel 3: $A[\widehat{(n+1)}^+,\Bb^s,\Ba^s,1^-,2^+,\ldots,(n-2)^+\,|\,(n-1)^+,\widehat{n}^+]$}

\begin{figure}[H]
    \centering
    \includegraphics[width=0.70\textwidth]{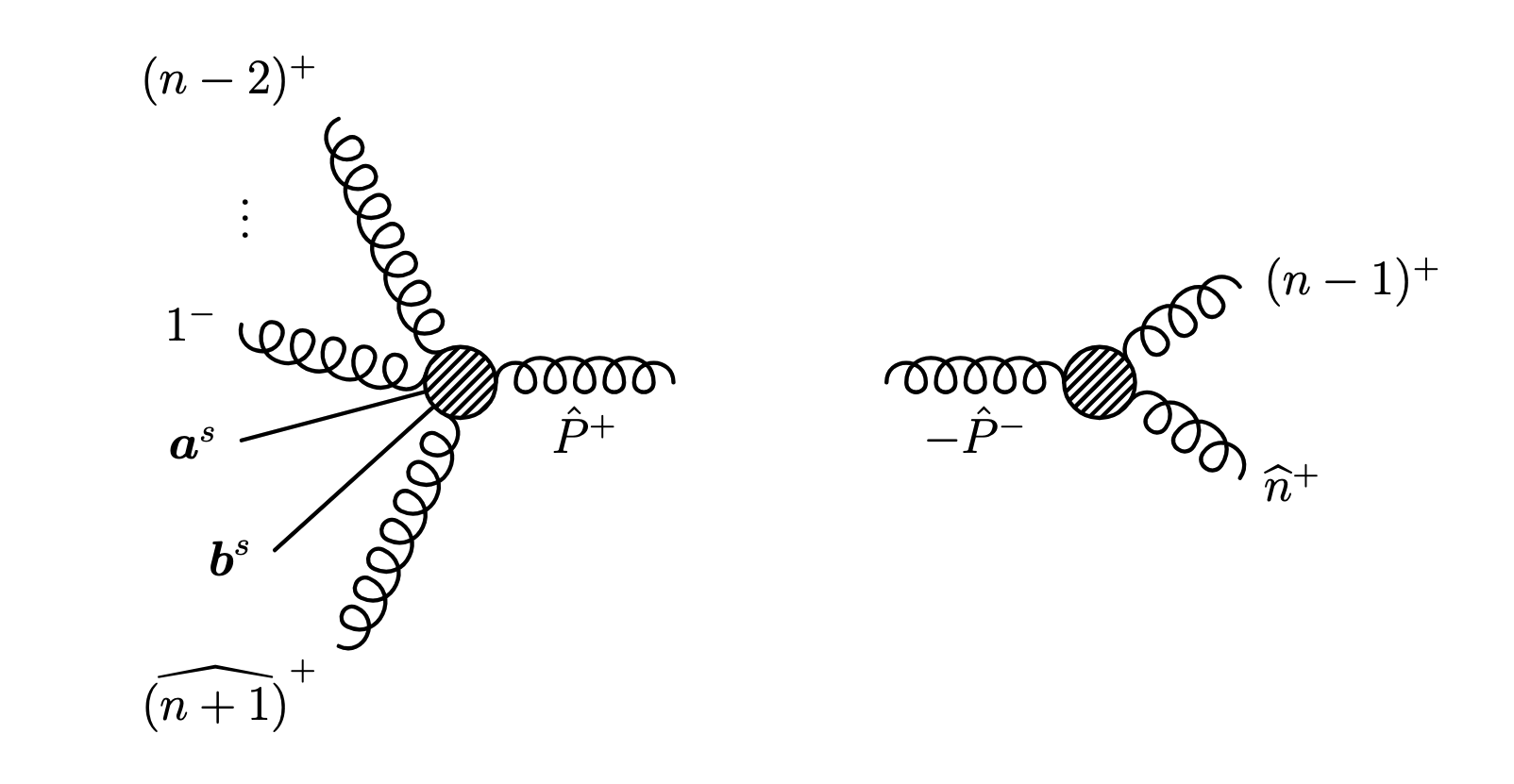}
    \caption{\centering Factorisation channel contributing to $A[\widehat{(n+1)}^+,\Bb^s,\Ba^s,1^-,2^+,\ldots,(n-2)^+\,|\,(n-1)^+,\widehat{n}^+]$}
    \label{Channel_3}
\end{figure}

The remaining channel in fig.~\ref{Channel_3} is kinematically absent. Its right sub-amplitude is forced onto anti-MHV three-point kinematics as both leg $\widehat{n}$ and leg $(n-1)$ have positive helicity. Therefore, $\langle \widehat{n} \quad n-1 \rangle \, = \, 0$. But the chosen shift does not generate a corresponding pole. So, $A[\widehat{(n+1)}^+,\Bb^s,\Ba^s,1^-,2^+,\ldots,(n-2)^+\,|\,(n-1)^+,\widehat{n}^+]$ does not contribute.

Finally, adding the contributions from the two channels in eq.~\eqref{eq_single_minus_position_1_channel_1} and eq.~\eqref{eq_single_minus_position_1_channel_2}, we get:
\begin{align}
    \nonumber& A[\Ba^s, 1^- , 2^+ , \ldots , (n+1)^+ , \Bb^s] \\*
    &= \nonumber A[\Ba^0, 1^- , 2^+ , \ldots , (n+1)^+ , \Bb^0] \,\left( \frac{\langle \boldsymbol{ab} \rangle}{m} \right)^{2s}  \\*
    & \quad- i \,\sum_{x=1}^{2s} \begin{pmatrix}
        2s \\
        x
    \end{pmatrix} m^{-2s} \frac{\langle 1 | \slashed{p}_{a1} X_{1, n-1} | n+1 ]^{2 - x} \,[1 |X_{1, n-1} | n+1]^{x - 1}}{\left( \prod_{k=1}^{n} \tau_{a12 \ldots k} \right) \,\left( \prod_{l = 1} ^{n} \langle \,l \,l+1 \,\rangle \right)} \,\langle \boldsymbol{ab} \rangle^{2s - x} \,(\langle \Ba 1 \rangle \langle \Bb 1 \rangle)^x .
\end{align}
This agrees with the form of the amplitude in eq.~\eqref{eq_single_minus_position_1} with $n$ replaced by $n+1$. This completes the inductive proof of eq.~\eqref{eq_single_minus_position_1} for $n \geq 3$.

\subsection{\underline{Case: $j=2$} 
}\label{subsec_case_2}
When the negative-helicity gluon is moved to the second position, it is more convenient to use a $[2,1\rangle$ shift. The first channel now peels off the positive-helicity gluon adjacent to the massive leg, while the remaining channels contribute to the scalar single-minus amplitude modulo
\[\left( \frac{\langle \Ba \Bb \rangle}{m} \right)^{2s} .\]

We stress that the first BCFW channel has a three-point plus amplitude and a $(n+1)$-point single-minus amplitude with the negative-helicity gluon at the first position. This $(n+1)$-point single-minus sub-amplitude follows the form in eq.~\eqref{eq_single_minus_position_1}; therefore, this sub-amplitude has at least five external legs. Hence, $n \geq 4$. So, the proof below verifies eq.~\eqref{eq_single_minus_position_2} for $n \geq 4$. 

Under $[2,1\rangle$ BCFW shift, $A[\Ba^s, 1^+ , 2^- , 3^+ , \ldots , n^+ , \Bb^s]$ decomposes into the following channels:
{\allowdisplaybreaks
\begin{align}
     \nonumber& A[\Ba^s, 1^+ , 2^- , 3^+ , \ldots , n^+ , \Bb^s] \\*
    &= \nonumber A[\Ba^s, \hat{1}^+  | \, \hat{2}^- , 3^+ , \ldots , n^+ , \Bb^s] + \sum_{j=3}^{n} A[(j+1)^+ , \ldots , n^+ , \Bb^s, \Ba^s, \hat{1}^+  | \, \hat{2}^- , 3^+ , \ldots , j^+] \\
    &= \nonumber A[\Ba^s, \hat{1}^+ , \hat{\boldsymbol{P}}^s] \,\frac{i}{\tau_{a1}} \,A[-\hat{\boldsymbol{P}}^s, \hat{2}^- , 3^+ , \ldots , n^+ , \Bb^s] \\*
    \nonumber& \qquad + \sum_{j=3}^{n} A[(j+1)^+ , \ldots , n^+ , \Bb^s, \Ba^s, \hat{1}^+ , \hat{P}^+ ] \,\frac{i}{s_{23\ldots j}} \,A[-\hat{P}^- , \hat{2}^- , 3^+ , \ldots , j^+] \\
    &= \nonumber i \,\frac{\langle 2 | \Ba | 1 ]}{ \langle 2 1 \rangle } \,\left( \frac{\langle \Ba \hat{\boldsymbol{P}}^I \rangle}{m} \right)^{2s} \,\frac{i}{\tau_{a1}} \,\left( A[-\hat{\boldsymbol{P}}^0, \hat{2}^- , 3^+ , \ldots , n^+ , \Bb^0] \left( \frac{\langle -\hat{\boldsymbol{P}}_I \Bb \rangle}{m} \right)^{2s} \right. \\*
     \nonumber& \quad \left.
    - i\,\sum_{k=1}^{2s} \begin{pmatrix}
        2s\\
        k
    \end{pmatrix} m^{-2s} \,
    \frac{
        \langle 2 |
        \slashed{p}_{-\hat{\boldsymbol{P}}\hat{2}}
        \prod_{r=\hat{2}}^{n-2}
        \left\{
            \slashed{p}_{-\hat{P}\hat{2}\ldots r}\,
            \slashed{p}_{r+1}
            + \tau_{-\hat{P}\hat{2}\ldots r}
        \right\}
        | n ]^{2-k}
    }{
        \left(
            \prod_{v=2}^{n-1}
            \tau_{-\hat{P}\hat{2}\ldots v}
        \right)
        \left(
            \prod_{l=2}^{n-1}
            \langle l\,l+1\rangle
        \right)
    }
    \right. \\*
    \nonumber& \qquad\qquad \left.
    \times [\hat{2} |
    \prod_{u=\hat{2}}^{n-2}
    \left\{
        \slashed{p}_{-\hat{P}\hat{2}\ldots u}\,
        \slashed{p}_{u+1}
        + \tau_{-\hat{P}\hat{2}\ldots u}
    \right\}
    | n ]^{k-1}
    \right. \ \left.\langle -\hat{\boldsymbol{P}}_I\Bb \rangle^{2s - k} \,(\langle -\hat{\boldsymbol{P}}_I 2 \rangle \langle \Bb 2 \rangle)^k \right) \\*
    \nonumber& + \sum_{j=3}^{n} A[(j+1)^+ , \ldots , n^+ , \Bb^0, \Ba^0, \hat{1}^+  | \, \hat{2}^- , 3^+ , \ldots , j^+] \left( \frac{\langle \Ba \Bb \rangle}{m} \right)^{2s} \\
    &= \nonumber A[\Ba^0, 1^+ , 2^- , 3^+ , \ldots , n^+ , \Bb^0] \,\left( \frac{\langle \Ba \Bb \rangle}{m} \right)^{2s} \\*
    & \qquad - i \,\sum_{j=1}^{2s} \begin{pmatrix}
        2s \\
        j
    \end{pmatrix} m^{-2s} \frac{ \left( [ 1| \slashed{p}_{a12} |2 \rangle \,\langle 2 | \slashed{p}_{a12} X_{2, n-2} | n ] \right)^{2 - j} \,[1 |X_{1, n-2} | n]^{j - 1}}{\left( \prod_{k=1}^{n-1} \tau_{a12 \ldots k} \right) \,\left( \prod_{l = 1} ^{n-1} \langle \,l \,l+1 \,\rangle \right)}  \nonumber\\*
    & \hspace{3cm} \times \,\langle \boldsymbol{ab} \rangle^{2s - j} \,(\langle \Ba 2 \rangle \langle \Bb 2 \rangle)^j .
\end{align}
}
This concludes the proof of eq.~\eqref{eq_single_minus_position_2} for $n \geq 4$. Ref.~\cite{Das:2026cae} also verifies that eq.~\eqref{eq_single_minus_position_2} is valid for $n=3$.

\subsection{\underline{Case: $j=n-1$} }\label{subsec_case_3}

Using the reflection identity
\begin{equation}
A[\Ba^{s},1,\ldots,n,\Bb^{s}]
=
(-1)^{n+2s}
A[\Bb^{s},n,\ldots,1,\Ba^{s}] , \label{eq_reflection_identity}
\end{equation}
and the form of the single-minus amplitude with the second gluon carrying negative helicity in  eq.~\eqref{eq_single_minus_position_2}, we find
{\allowdisplaybreaks
\begin{align}
&A[\Ba^s,1^+,\ldots,(n-1)^-,n^+,
\Bb^s]
\nonumber\\*
&=
(-1)^{n+2s}
A[\Bb^s,n^+,(n-1)^-,\ldots,1^+,
\Ba^s]
\nonumber\\
&=
(-1)^n
A[\Bb^0,n^+,(n-1)^-,\ldots,1^+,
\Ba^0]
\left(\frac{\langle\boldsymbol{a b}\rangle}{m}\right)^{2s}
\nonumber\\*
&\nonumber \qquad
-i\sum_{x=1}^{2s} \langle\boldsymbol{b a}\rangle^{2s-x}
\left(
\langle\Bb\,n-1\rangle
\langle\Ba\,n-1\rangle
\right)^x 
\frac{
[n|\prod_{k=n}^{3}
\left(
\slashed p_{bn\cdots k}\slashed p_{k-1}
+\tau_{bn\cdots k}
\right)|1]^{x-1}
(-1)^{2s+n}
}
{
\tau_{bn}\cdots\tau_{bn\cdots2}
\langle n\,n-1\rangle\cdots\langle2\,1\rangle
} \\*
& \qquad \times \binom{2s}{x} \,m^{-2s} \left(
[n|\slashed p_{bn(n-1)}|n-1\rangle
\langle n-1|\slashed p_{bn(n-1)} \prod_{k=n-1}^{3}
\left(
\slashed p_{bn\cdots k}\slashed p_{k-1}
+\tau_{bn\cdots k}
\right) |1]
\right)^{2-x} .
\label{eq:jnminusone_reflection_intermediate}
\end{align}
}

By momentum conservation,
\begin{equation}
p_{bn\cdots k}
=
-p_{a1\cdots(k-1)},
\qquad
\tau_{bn\cdots k}
=
\tau_{a1\cdots(k-1)} . \label{eq_momentum_conservation_reflection}
\end{equation}
A bit of algebraic manipulation leads to
\begin{align}
&
\left(
\slashed p_{bn\cdots k}\slashed p_{k-1}
+\tau_{bn\cdots k}
\right) = \left(
-\slashed p_{a1\cdots(k-1)}\slashed p_{k-1}
+\tau_{a1\cdots(k-1)}
\right) = \left(
\slashed p_{k-1}\slashed p_{a1\cdots(k-2)}
+\tau_{a1\cdots(k-2)}
\right) .\label{eq:Y_full_rewrite}
\end{align}
Using eq.~\eqref{eq_momentum_conservation_reflection}, we get:
\begin{equation}
    \tau_{bn}\cdots\tau_{bn\cdots2}
\langle n\,n-1\rangle\cdots\langle2\,1\rangle = (-1)^{n-1} \,D_n , \label{eq_denominator_reflection}
\end{equation}
where the factor of $(-1)^{n-1}$ appears due to interchanging the two spinors in each of the $(n-1)$ spinor angle brackets.

Substituting eq.~\eqref{eq_momentum_conservation_reflection}, eq.~\eqref{eq:Y_full_rewrite} and eq.~\eqref{eq_denominator_reflection} into
eq.~\eqref{eq:jnminusone_reflection_intermediate}, and reversing the order of the spinor strings in the numerator inside the summation, gives
{\allowdisplaybreaks
\begin{align}
&A[\Ba^s,1^+,\ldots,(n-1)^-,n^+,
\Bb^s]
\nonumber\\*
&=
A[\Ba^0,1^+,\ldots,(n-1)^-,n^+,
\Bb^0]
\left(\frac{\langle\boldsymbol{a b}\rangle}{m}\right)^{2s}
\nonumber\\*
&\quad
-i\sum_{x=1}^{2s}
\binom{2s}{x}m^{-2s}
 \nonumber\\*
    & \qquad \frac{
\left( \langle n-1|\left(-\slashed p_{a1\cdots(n-2)}\right) |n] [1|X_{1,n-3} \left(-\slashed p_{a1\cdots(n-2)}\right) |n-1\rangle
\right)^{2-x} (-1)^{2s+n}}
{(-1)^{n-1} \,D_n}
\nonumber \nonumber\\*
&\nonumber \qquad \times
\left( - [1|X_{1,n-2}|n] \right)^{x-1}
\langle\boldsymbol{b a}\rangle^{2s-x}
\left(
\langle\Ba\,n-1\rangle
\langle\Bb\,n-1\rangle
\right)^x  \\
&=
A[\Ba^0,1^+,\ldots,(n-1)^-,n^+,
\Bb^0]
\left(\frac{\langle\boldsymbol{a b}\rangle}{m}\right)^{2s}
\nonumber\\*
&\quad
-i\sum_{x=1}^{2s}
\binom{2s}{x}m^{-2s}
\frac{
\left(
[1|X_{1,n-3}\slashed p_{a1\cdots(n-1)}|n-1\rangle
\langle n-1|\slashed p_{a1\cdots(n-1)}|n]
\right)^{2-x} [1|X_{1,n-2}|n]^{x-1}
}
{D_n}
\nonumber\\*
&\hspace{3cm} \times
\langle\boldsymbol{a b}\rangle^{2s-x}
\left(
\langle\Ba\,n-1\rangle
\langle\Bb\,n-1\rangle
\right)^x . 
\label{eq:jnminusone_endpoint_final}
\end{align}
}
This proves the single-minus formula for $j=n-1$ in eq.~\eqref{eq_single_minus_position_n-1}. As we are using eq.~\eqref{eq_single_minus_position_2}, this proof covers the cases where $n \geq 3$.

\subsection{\underline{Case: $j=n$} }\label{subsec_case_4}

Using the reflection identity in eq.~\eqref{eq_reflection_identity} and the form of the single-minus amplitude with the first gluon carrying negative helicity in  eq.~\eqref{eq_single_minus_position_1}, we find
\begin{align}
&A[\Ba^s,1^+,2^+,\ldots,n^-,
\Bb^s]
\nonumber\\*
&=
(-1)^{n+2s}
A[\Bb^s,n^-,\ldots,2^+,1^+,
\Ba^s]
\nonumber\\
&=
(-1)^n
A[\Bb^0,n^-,\ldots,2^+,1^+,
\Ba^0]
\left(\frac{\langle\boldsymbol{a b}\rangle}{m}\right)^{2s}
\nonumber\\*
&\quad
-i\sum_{x=1}^{2s}
\frac{\begin{aligned}
&\textstyle \left(
\langle n|\slashed p_b\,\prod_{k=n}^{3}
\left(
\slashed p_{bn\cdots k}\slashed p_{k-1}
+\tau_{bn\cdots k}
\right)|1]
\right)^{2-x}\\
&\qquad\textstyle [n|\prod_{k=n}^{3}
\left(
\slashed p_{bn\cdots k}\slashed p_{k-1}
+\tau_{bn\cdots k}
\right)|1]^{x-1}
(-1)^{n+2s}
\end{aligned}}
{
\tau_{bn}\cdots\tau_{bn\cdots2}
\langle n\,n-1\rangle\cdots\langle2\,1\rangle
}
\nonumber\\*
&\hspace{3cm}  \times
\binom{2s}{x} \,m^{-2s} \,\langle\boldsymbol{b a}\rangle^{2s-x}
\left(
\langle\Bb n\rangle
\langle\Ba n\rangle
\right)^x , \label{eq:jn_reflection_intermediate}
\end{align}

Substituting eq.~\eqref{eq_momentum_conservation_reflection}, eq.~\eqref{eq:Y_full_rewrite} and eq.~\eqref{eq_denominator_reflection} into eq.~\eqref{eq:jn_reflection_intermediate}, and reversing the order of the spinor strings in the numerator inside the summation, gives
{\allowdisplaybreaks

\begin{align}
&A[\Ba^s,1^+,\ldots,n^-,
\Bb^s]
\nonumber\\*
&=
A[\Ba^0,1^+,\ldots,n^-,
\Bb^0]
\left(\frac{\langle\boldsymbol{a b}\rangle}{m}\right)^{2s}
\nonumber\\*
&\quad
-i\sum_{x=1}^{2s}
\binom{2s}{x}m^{-2s}
\frac{
\left(
-[1|X_{1,n-2}\slashed p_{a1\cdots n}|n\rangle
\right)^{2-x}
\left(
-[1|X_{1,n-2}|n]
\right)^{x-1} (-1)^{n+2s}
}
{
(-1)^{n-1} \,D_n 
}
 \nonumber\\*
    & \qquad\qquad \times  \langle\boldsymbol{b a}\rangle^{2s-x}
\left(
\langle\Ba n\rangle
\langle\Bb n\rangle
\right)^x
\nonumber \nonumber\\
&=
A[\Ba^0,1^+,\ldots,n^-,
\Bb^0]
\left(\frac{\langle\boldsymbol{a b}\rangle}{m}\right)^{2s}
\nonumber\\*
&\quad
-i\sum_{x=1}^{2s}
\binom{2s}{x}m^{-2s}
\frac{
(-1)^x
\left(
[1|X_{1,n-2}\slashed p_{a1\cdots n}|n\rangle
\right)^{2-x}
[1|X_{1,n-2}|n]^{x-1}
}
{D_n}  \nonumber\\*
    & \hspace{3cm}  \times \langle\boldsymbol{a b}\rangle^{2s-x}
\left(
\langle\Ba n\rangle
\langle\Bb n\rangle
\right)^x .
\end{align}}
This proves eq.~\eqref{eq_single_minus_position_n}, and this is valid for $n \geq 3$ as we are using eq.~\eqref{eq_single_minus_position_1}, which encompasses the cases with $n \geq 3$, for this proof.

\subsection{\underline{Case: $3 \leq j \leq n-2$} 
}\label{subsec_case_5}

Finally, we prove the relation in eq.~\eqref{eq_single_minus_position_j} for $3 \leq j \leq n-2$. Here, the range of $j$ naturally implies $n \geq 5$. The proof proceeds in two nested steps. First, the case $j=3$ is obtained from the BCFW recursion with $[2,1\rangle$ shift. Then utilising the same shift, we establish the general formula in eq.~\eqref{eq_single_minus_position_j} using induction.

We first show that $A[\Ba^s , 1^+ , 2^+ , 3^- , 4^+ , \ldots , n^+ , \Bb^s]$ has the form mentioned in eq.~\eqref{eq_single_minus_position_j} for $j=3$, which serves the purpose of the base case.

Under $[2,1\rangle$ BCFW shift, $A[\Ba^s , 1^+ , 2^+ , 3^- , 4^+ , \ldots , n^+ , \Bb^s]$ decomposes into the following channels:
\begin{align}
    &A[\Ba^s , 1^+ , 2^+ , 3^- , 4^+ , \ldots , n^+ , \Bb^s]\nonumber\\*[0.6em]
    &= \nonumber A[\Ba^s , \hat{1}^+ | \,\hat{2}^+ , 3^- , 4^+ , \ldots , n^+ , \Bb^s]  + A[4^+ , \ldots , n^+ , \Bb^s , \Ba^s , \hat{1}^+ | \,\hat{2}^+ , 3^-] \\*
    & \qquad + \sum_{k=4}^{n} A[(k+1)^+ , \ldots , n^+ , \Bb^s , \Ba^s , \hat{1}^+ | \,\hat{2}^+ , 3^- , 4^+ , \ldots , k^+] . \label{eq_single_minus_position_3}
\end{align}

Now, let's focus on the first term on the right-hand side of eq.~\eqref{eq_single_minus_position_3},
{\allowdisplaybreaks
\begin{align}
    &\nonumber A[\Ba^s , \hat{1}^+ | \,\hat{2}^+ , 3^- , 4^+ , \ldots , n^+ , \Bb^s] \\*
    &= \nonumber A[\Ba^s , \hat{1}^+ , \hat{\boldsymbol{P}}^s] \,\frac{i}{\tau_{a1}} \,A[-\hat{\boldsymbol{P}}^s , \hat{2}^+ , 3^- , 4^+ , \ldots , n^+ , \Bb^s] \\
    &= \nonumber i \,\frac{\langle 2 | \Ba | \hat{1} ]}{\langle 2 \hat{1} \rangle} \left( \frac{\langle \Ba \hat{\boldsymbol{P}}^I \rangle}{m} \right)^{2s} \,\frac{i}{\tau_{a1}} \left.\Bigg\{ A[-\hat{\boldsymbol{P}}^0 , \hat{2}^+ , 3^- , 4^+ , \ldots , n^+ , \Bb^0] \left( \frac{\langle -\hat{\boldsymbol{P}}_I \Bb \rangle}{m} \right)^{2s} \right.\\*
    &\nonumber \quad \left. - i \,\sum_{x=1}^{2s} \begin{pmatrix}
        2s \\
        x
    \end{pmatrix} m^{-2s} \frac{ \left( [ \hat{2}| \slashed{p}_{-\hat{\boldsymbol{P}} \hat{2} 3} |3 \rangle \,\langle 3 | \slashed{p}_{-\hat{P}\hat{2}3} \prod_{u=3}^{n-2} \left\{  \slashed{p}_{-\hat{P}\hat{2} \ldots u} \,\slashed{p}_{u+1} + \tau_{-\hat{P}\hat{2} \ldots u} \right\} | n ] \right)^{2 - x}}{\left( \prod_{k=\hat{2}}^{n-1} \tau_{-\hat{P}\hat{2} \ldots k} \right) \,\left( \prod_{l = \hat{2}} ^{n-1} \langle \,l \,l+1 \,\rangle \right)} \right.\\*
    & \qquad\qquad  \left. \times \,[\hat{2} | \prod_{v=\hat{2}}^{n-2}\left\{  \slashed{p}_{-\hat{P}\hat{2} \ldots v} \,\slashed{p}_{v+1} + \tau_{-\hat{P}\hat{2} \ldots v} \right\} | n]^{x - 1} \,\langle -\hat{\boldsymbol{P}}_I \Bb \rangle^{2s - x} \,(\langle -\hat{\boldsymbol{P}}_I 3 \rangle \langle \Bb 3 \rangle)^x \right.\Bigg\} . \label{eq_single_minus_position_3_channel_1}
\end{align}}
To simplify this, let's first calculate $[ \hat{2} |$ for the $\Ba\hat{1}$-channel.
\[ \tau_{a\hat{1}} = 0 \,\implies \tau_{a1} - z \,\langle 2 | \Ba | 1] = 0 \,\implies z = \frac{\tau_{a1}}{\langle 2 | \Ba | 1]} . \]
 \begin{flalign*}
     \text{Therefore, } \quad [ \hat{2} | = [ 2 | +  \frac{\tau_{a1}}{\langle 2 | \Ba | 1]} [1| = \frac{[1 | \left( \slashed{p}_{a1} \slashed{p}_2 + \tau_{a1}\right)}{\langle 2 | \Ba | 1]} . &&
 \end{flalign*}
Now, we use this form of $[\hat{2}|$ to  simplify the relation in eq.~\eqref{eq_single_minus_position_3_channel_1}, 
\begin{align}
    &\nonumber A[\Ba^s , \hat{1}^+ | \,\hat{2}^+ , 3^- , 4^+ , \ldots , n^+ , \Bb^s] \\*
    &= \nonumber A[\Ba^0 , \hat{1}^+ | \,\hat{2}^+ , 3^- , 4^+ , \ldots , n^+ , \Bb^0] \left( \frac{\langle \boldsymbol{a b} \rangle}{m} \right)^{2s} \\*
    &\nonumber \quad \left. - i \,\sum_{x=1}^{2s} \begin{pmatrix}
        2s \\
        x
    \end{pmatrix} m^{-2s} \,\langle \boldsymbol{a b} \rangle^{2s - x} \,(\langle \Ba 3 \rangle \langle \Bb 3 \rangle)^x \right.\\*
    & \qquad\qquad  \left. \times \,\Bigg\{ \frac{ \left( [ 1| X_{1,1} \,\slashed{p}_{a123} |3 \rangle \,\langle 3 | \slashed{p}_{a123} \,X_{3,n-2} | n ] \right)^{2 - x} \,[1 | X_{1,n-2} | n]^{x - 1}}{\left( \prod_{k=1}^{n-1} \tau_{a12 \ldots k} \right) \,\left( \prod_{l = 1} ^{n-1} \langle \,l \,l+1 \,\rangle \right)} \Bigg\} \right. . \label{eq_single_minus_position_3_diagram_1}
\end{align}

The second term on the right-hand side of eq.~\eqref{eq_single_minus_position_3},
\begin{align}
    A[4^+ , \ldots , n^+ , \Bb^s , \Ba^s , \hat{1}^+ | \,\hat{2}^+ , 3^-] = A[4^+ , \ldots , n^+ , \Bb^s , \Ba^s , \hat{1}^+ , \hat{P}^+] \,\frac{i}{s_{23}} \,A[-\hat{P}^- , \hat{2}^+ , 3^-] , \label{eq_single_minus_position_3_diagram_2}
\end{align}
involves an MHV sub-amplitude as $\langle \hat{2} 3 \rangle = 0$ does not contribute to any pole but $[ \hat{2} 3 ] = 0$ does. Therefore, eq.~\eqref{eq_single_minus_position_3_diagram_2} gives
\begin{align}
    A[4^+ , \ldots , n^+ , \Bb^s , \Ba^s , \hat{1}^+ | \,\hat{2}^+ , 3^-] = A[4^+ , \ldots , n^+ , \Bb^0 , \Ba^0 , \hat{1}^+ | \,\hat{2}^+ , 3^-] \left(\frac{\langle \boldsymbol{ab} \rangle}{m}\right)^{2s} . \label{eq_single_minus_position_3_diagram_2_final}
\end{align}

Also, $\forall \ k \in \{4, \ldots, n\}$
\begin{align}
    &\nonumber A[(k+1)^+ , \ldots , n^+ , \Bb^s , \Ba^s , \hat{1}^+ | \,\hat{2}^+ , 3^- , 4^+ , \ldots , k^+] \\*
    &= \nonumber A[(k+1)^+ , \ldots , n^+ , \Bb^s , \Ba^s , \hat{1}^+ , \hat{P}^+] \,\frac{i}{s_{23\ldots k}} \,A[-\hat{P}^- , \hat{2}^+ , 3^- , 4^+ , \ldots , k^+] ,
\end{align}
where the right sub-amplitude is an MHV amplitude. Therefore, $\forall \ k \in \{4, \ldots, n\}$
\begin{align}
    &\nonumber A[(k+1)^+ , \ldots , n^+ , \Bb^s , \Ba^s , \hat{1}^+ | \,\hat{2}^+ , 3^- , 4^+ , \ldots , k^+] \\*
    &= \nonumber A[(k+1)^+ , \ldots , n^+ , \Bb^0 , \Ba^0 , \hat{1}^+ , \hat{P}^+] \left(\frac{\langle \boldsymbol{ab} \rangle}{m}\right)^{2s} \,\frac{i}{s_{23\ldots k}} \,A[-\hat{P}^- , \hat{2}^+ , 3^- , 4^+ , \ldots , k^+] \\
    &=  A[(k+1)^+ , \ldots , n^+ , \Bb^0 , \Ba^0 , \hat{1}^+ | \,\hat{2}^+ , 3^- , 4^+ , \ldots , k^+] \left(\frac{\langle \boldsymbol{ab} \rangle}{m}\right)^{2s} . \label{eq_single_minus_position_3_diagram_3}
\end{align}
Adding the different channels calculated in eq.~\eqref{eq_single_minus_position_3_diagram_1}, eq.~\eqref{eq_single_minus_position_3_diagram_2_final} and eq.~\eqref{eq_single_minus_position_3_diagram_3}, we get the base case of our inductive proof.
\begin{align}
    &\nonumber A[\Ba^s , 1^+ , 2^+ , 3^- , 4^+ , \ldots , n^+ , \Bb^s] \\*
    &= \nonumber A[\Ba^0 , {1}^+ , {2}^+ , 3^- , 4^+ , \ldots , n^+ , \Bb^0] \left( \frac{\langle \boldsymbol{a b} \rangle}{m} \right)^{2s} \\*
    &\nonumber \quad \left. - i \,\sum_{x=1}^{2s} \begin{pmatrix}
        2s \\
        x
    \end{pmatrix} m^{-2s} \,\langle \boldsymbol{a b} \rangle^{2s - x} \,(\langle \Ba 3 \rangle \langle \Bb 3 \rangle)^x \right.\\*
    & \qquad\qquad  \left. \times \,\Bigg\{ \frac{ \left( [ 1| X_{1,1} \,\slashed{p}_{a123} |3 \rangle \,\langle 3 | \slashed{p}_{a123} \,X_{3,n-2} | n ] \right)^{2 - x} \,[1 | X_{1,n-2} | n]^{x - 1}}{\left( \prod_{k=1}^{n-1} \tau_{a12 \ldots k} \right) \,\left( \prod_{l = 1} ^{n-1} \langle \,l \,l+1 \,\rangle \right)} \Bigg\} \right. .
\end{align}

For the inductive step, we perform the same $[2,1\rangle$ BCFW shift, which yields the following decomposition of $A[\Ba^s, 1^+ , \ldots , (j+1)^- , \ldots , n^+ , \Bb^s]$. All the channels except the first one contribute to the scalar part of the amplitude modulo $\left( {\langle \boldsymbol{a b} \rangle}/{m} \right)^{2s}$.

\begin{align}
    &\nonumber A[\Ba^s, 1^+ , \ldots , (j+1)^- , \ldots , n^+ , \Bb^s]\\*
    &= \nonumber A[\Ba^s , 
    \hat{1}^+ | \,\hat{2}^+ , 3^+ , \ldots , (j+1)^- , \ldots , n^+ , \Bb^s] \\*
    &\nonumber \quad + A[4^+ , \ldots , (j+1)^- , \ldots , n^+ , \Bb^s , \Ba^s , 
    \hat{1}^+ |  \,\hat{2}^+ , 3^+] \\*
    &\nonumber \qquad + A[(j+2)^+, \ldots , n^+ , \Bb^s , \Ba^s , 
    \hat{1}^+ | \,\hat{2}^+ , 3^+ , \ldots , (j+1)^-]\\*
     & \qquad + \sum_{k=j+2}^{n} A[(k+1)^+ , \ldots , n^+ , \Bb^s , \Ba^s , 
    \hat{1}^+ | \,\hat{2}^+ , 3^+ , \ldots , (j+1)^- , (j+2)^+ , \ldots , k^+] . \label{eq_single_minus_position_j_BCFW_channels}
\end{align}

For the first term in eq.~\eqref{eq_single_minus_position_j_BCFW_channels}, we obtain
{\allowdisplaybreaks
\begin{align}
    &\nonumber A[\Ba^s , 
    \hat{1}^+ | \,\hat{2}^+ , 3^+ , \ldots , (j+1)^- , \ldots , n^+ , \Bb^s] \\*
    &= \nonumber A[\Ba^s , \hat{1}^+ , \hat{\boldsymbol{P}}^s] \,\frac{i}{\tau_{a1}} \,A[-\hat{\boldsymbol{P}}^s , \hat{2}^+ , 3^+ , \ldots , (j+1)^- , \ldots , n^+ , \Bb^s] \\
    &= \nonumber i \,\frac{\langle 2| \Ba | \hat{1} ]}{\langle 2 \hat{1} \rangle} \left( \frac{\langle \Ba \hat{\boldsymbol{P}}^I \rangle}{m} \right)^{2s} \,\frac{i}{\tau_{a1}} \left.\Bigg\{ A[-\hat{\boldsymbol{P}}^0 , \hat{2}^+ , 3^+ , \ldots , (j+1)^- , \ldots , n^+ , \Bb^0] \left( \frac{\langle -\hat{\boldsymbol{P}}_I \Bb \rangle}{m} \right)^{2s} \right.\\*
    &\nonumber \quad \left. - i \,\sum_{x=1}^{2s} \begin{pmatrix}
        2s \\
        x
    \end{pmatrix} m^{-2s} \,[\hat{2} | \prod_{v=\hat{2}}^{n-2}\left\{  \slashed{p}_{-\hat{P}\hat{2} \ldots v} \,\slashed{p}_{v+1} + \tau_{-\hat{P}\hat{2} \ldots v} \right\} | n]^{x - 1} \right. \nonumber\\*
    & \qquad \left.\,\langle -\hat{\boldsymbol{P}}_I \Bb \rangle^{2s - x} \,(\langle -\hat{\boldsymbol{P}}_I \,j+1 \rangle \langle \Bb \,j+1 \rangle)^x \right. \nonumber\\*
    &\nonumber \qquad  \times  \frac{ \left( [ \hat{2}| \prod_{u=\hat{2}}^{j-1}\left\{  \slashed{p}_{-\hat{P}\hat{2} \ldots u} \,\slashed{p}_{u+1} + \tau_{-\hat{P}\hat{2} \ldots u} \right\} \slashed{p}_{-\hat{\boldsymbol{P}} \hat{2} \ldots (j+1)} | j+1 \rangle \right)^{2 - x} }{\left(  \prod_{k=\hat{2}}^{n-1}\tau_{-\hat{P}\hat{2} \ldots k} \right) \,\left( \prod_{l = \hat{2}} ^{n-1} \langle \,l \,l+1 \,\rangle \right)} \left.\right. \\*
    & \qquad \left. \times \left( \,\langle j+1 | \slashed{p}_{-\hat{P}\hat{2}\ldots (j+1)} \prod_{u=j+1}^{n-2} \left\{  \slashed{p}_{-\hat{P}\hat{2} \ldots u} \,\slashed{p}_{u+1} + \tau_{-\hat{P}\hat{2} \ldots u} \right\} | n ] \right)^{2 - x}\right.\Bigg\} . \label{eq_single_minus_position_j+1_term_1}
\end{align}}
We use
\[[ \hat{2} | = [ 2 | +  \frac{\tau_{a1}}{\langle 2 | \Ba | 1]} [1| = \frac{[1 | \left( \slashed{p}_{a1} \slashed{p}_2 + \tau_{a1}\right)}{\langle 2 | \Ba | 1]} \, \]
to simplify eq.~\eqref{eq_single_minus_position_j+1_term_1}.
{\allowdisplaybreaks
\begin{align}
    &\nonumber A[\Ba^s , 
    \hat{1}^+ | \,\hat{2}^+ , 3^+ , \ldots , (j+1)^- , \ldots , n^+ , \Bb^s] \\*
    &= \nonumber A[\Ba^0 , 
    \hat{1}^+ | \,\hat{2}^+ , 3^+ , \ldots , (j+1)^- , \ldots , n^+ , \Bb^0] \left(\frac{\langle \boldsymbol{ab} \rangle}{m}\right)^{2s} \\*
    &\nonumber \quad \left. - i \,\sum_{x=1}^{2s} \begin{pmatrix}
        2s \\
        x
    \end{pmatrix} m^{-2s} \,[1 | \prod_{v=1}^{n-2} \left\{  \slashed{p}_{a12 \ldots v} \,\slashed{p}_{v+1} + \tau_{a12 \ldots v} \right\} | n]^{x - 1} \right. \nonumber\\*
    & \qquad \left.\,\langle \boldsymbol{a b} \rangle^{2s - x} \,(\langle \Ba j+1 \rangle \langle \Bb j+1 \rangle)^x \right. \nonumber\\*
    &\nonumber \qquad  \times  \frac{ \left( [ 1| \prod_{u=1}^{j-1} \left\{ \slashed{p}_{a12 \ldots u} \,\slashed{p}_{u+1} + \tau_{a12 \ldots u} \right\} \slashed{p}_{a12 \ldots (j+1)} | j+1 \rangle \right)^{2 - x} }{\left( \prod_{k=1}^{n-1} \tau_{a12 \ldots k} \right) \,\left( \prod_{l = 1} ^{n-1} \langle \,l \,l+1 \,\rangle \right)} \left.\right. \\*
    &\nonumber \qquad \left. \times \left( \,\langle j+1 | \slashed{p}_{a12\ldots (j+1)} \prod_{u=j+1}^{n-2} \left\{ \slashed{p}_{a12 \ldots u} \,\slashed{p}_{u+1} + \tau_{a12 \ldots u} \right\} | n ] \right)^{2 - x}\right.\Bigg\} \\
    &= \nonumber A[\Ba^0 , 
    \hat{1}^+ | \,\hat{2}^+ , 3^+ , \ldots , (j+1)^- , \ldots , n^+ , \Bb^0] \left(\frac{\langle \boldsymbol{ab} \rangle}{m}\right)^{2s} \\*
    &\nonumber - i \,\sum_{x=1}^{2s} \begin{pmatrix}
        2s \\
        x
    \end{pmatrix} m^{-2s} \,\langle \boldsymbol{ab} \rangle^{2s - x} \,(\langle \Ba j+1 \rangle \langle \Bb j+1 \rangle)^x \\*
    &\qquad  \times \frac{ \left( [ 1| X_{1,j-1} \slashed{p}_{a1\ldots (j+1)} |j+1 \rangle \,\langle j+1 | \slashed{p}_{a1\ldots (j+1)} X_{j+1, n-2} | n ] \right)^{2 - x} \,[1 |X_{1, n-2} | n]^{x - 1}}{\left( \prod_{k=1}^{n-1} \tau_{a12 \ldots k} \right) \,\left( \prod_{l = 1} ^{n-1} \langle \,l \,l+1 \,\rangle \right)} . \label{eq_single_minus_position_j+1_channel_1}
\end{align}
}

For the second term in eq.~\eqref{eq_single_minus_position_j_BCFW_channels}, we obtain
\begin{align}
    &\nonumber A[4^+ , \ldots , (j+1)^- , \ldots , n^+ , \Bb^s , \Ba^s , 
    \hat{1}^+ |  \,\hat{2}^+ , 3^+]\\*
    &=  A[4^+ , \ldots , (j+1)^- , \ldots , n^+ , \Bb^s , \Ba^s , 
    \hat{1}^+ , \hat{P}^+] \,\frac{i}{s_{23}} \,A[ -\hat{P}^- , \hat{2}^+ , 3^+] .
\end{align}
The anti-MHV sub-amplitude in this BCFW channel has the kinematics such that $\langle \hat{2} 3 \rangle = 0 $, which does not produce any poles. Therefore, $A[4^+ , \ldots , (j+1)^- , \ldots , n^+ , \Bb^s , \Ba^s , \hat{1}^+ \ |  \ \hat{2}^+ , 3^+]$ has zero contribution to the amplitude in eq.~\eqref{eq_single_minus_position_j_BCFW_channels}.

Now, we focus on the third term.
\begin{align}
    &\nonumber A[(j+2)^+, \ldots , n^+ , \Bb^s , \Ba^s , 
    \hat{1}^+ | \,\hat{2}^+ , 3^+ , \ldots , (j+1)^-] \\*
    &= \nonumber A[(j+2)^+, \ldots , n^+ , \Bb^s , \Ba^s , 
    \hat{1}^+ , \hat{P}^+] \,\frac{i}{s_{23\ldots (j+1)}} A[-\hat{P}^- , \hat{2}^+ , 3^+ , \ldots , (j+1)^-] \\
    &= \nonumber A[(j+2)^+, \ldots , n^+ , \Bb^0 , \Ba^0 , 
    \hat{1}^+ , \hat{P}^+] \left( \frac{\langle \boldsymbol{a b} \rangle}{m} \right)^{2s} \,\frac{i}{s_{23\ldots (j+1)}} A[-\hat{P}^- , \hat{2}^+ , 3^+ , \ldots , (j+1)^-] \\
    &=  A[(j+2)^+, \ldots , n^+ , \Bb^0 , \Ba^0 , 
    \hat{1}^+ | \,\hat{2}^+ , 3^+ , \ldots , (j+1)^-] \left( \frac{\langle \boldsymbol{a b} \rangle}{m} \right)^{2s} . \label{eq_single_minus_position_j+1_channel_3}
\end{align}
Also,
\begin{align}
    &\nonumber A[(k+1)^+ , \ldots , n^+ , \Bb^s , \Ba^s , 
    \hat{1}^+ | \,\hat{2}^+ , 3^+ , \ldots , (j+1)^- , (j+2)^+ , \ldots , k^+] \\*
    &= \nonumber A[(k+1)^+, \ldots , n^+ , \Bb^s , \Ba^s , 
    \hat{1}^+ , \hat{P}^+] \, \nonumber\\*
    & \qquad \frac{i}{s_{23\ldots  k}} A[-\hat{P}^- , \hat{2}^+ , 3^+ , \ldots , (j+1)^- , (j+2)^+ , \ldots , k^+]  \nonumber\\
    &= \nonumber A[(k+1)^+, \ldots , n^+ , \Bb^0 , \Ba^0 , 
    \hat{1}^+ , \hat{P}^+] \left( \frac{\langle \boldsymbol{a b} \rangle}{m} \right)^{2s} \\*
    & \qquad \times \frac{i}{s_{23 \ldots k}} A[-\hat{P}^- , \hat{2}^+ , 3^+ , \ldots , (j+1)^- , (j+2)^+ , \ldots , k^+] \nonumber\\
    &=  A[(k+1)^+ , \ldots , n^+ , \Bb^0 , \Ba^0 , 
    \hat{1}^+ | \,\hat{2}^+ , 3^+ , \ldots , (j+1)^- , (j+2)^+ , \ldots , k^+] \left( \frac{\langle \boldsymbol{a b} \rangle}{m} \right)^{2s} , \label{eq_single_minus_position_j+1_channel_4}
\end{align}
for all $k \in \{j+2 , \ldots , n \}$.

Combining the channels with non-zero contributions in eq.~\eqref{eq_single_minus_position_j+1_channel_1}, eq.~\eqref{eq_single_minus_position_j+1_channel_3} and eq.~\eqref{eq_single_minus_position_j+1_channel_4}, we get
\begin{align}
    &\nonumber A[\Ba^s , 
    {1}^+ , {2}^+ , 3^+ , \ldots , (j+1)^- , \ldots , n^+ , \Bb^s] \\*
    &= \nonumber A[\Ba^0 , 
    {1}^+ , {2}^+ , 3^+ , \ldots , (j+1)^- , \ldots , n^+ , \Bb^0] \left(\frac{\langle \boldsymbol{ab} \rangle}{m}\right)^{2s} \\*
    &\nonumber - i \,\sum_{x=1}^{2s} \begin{pmatrix}
        2s \\
        x
    \end{pmatrix} m^{-2s} \,\langle \boldsymbol{ab} \rangle^{2s - x} \,(\langle \Ba j+1 \rangle \langle \Bb j+1 \rangle)^x \\*
    &\qquad  \times \frac{ \left( [ 1| X_{1,j-1} \slashed{p}_{a1\ldots (j+1)} |j+1 \rangle \,\langle j+1 | \slashed{p}_{a1\ldots (j+1)} X_{j+1, n-2} | n ] \right)^{2 - x} \,[1 |X_{1, n-2} | n]^{x - 1}}{\left( \prod_{k=1}^{n-1} \tau_{a12 \ldots k} \right) \,\left( \prod_{l = 1} ^{n-1} \langle \,l \,l+1 \,\rangle \right)} .
\end{align}
This agrees with eq.~\eqref{eq_single_minus_position_j} for the single-minus YM Compton amplitude where the gluon at $(j+1)^{th}$ position has negative helicity, thus concluding the inductive proof of eq.~\eqref{eq_single_minus_position_j} for $3 \leq j \leq n-2$.

\section{Compton Amplitudes in Abelian Gauge Theory}\label{QED_Compton_amplitudes}
We will use the permutation-sum method discussed in refs.~\cite{Mangano:1990by,Bern:2001df,Bern:2005ji,Lazopoulos:2021mna,Das:2026cae}
\begin{align}\label{eq:Photon_Compton_Perm}
        \mathcal{A}(\Ba^s,1,\dots,n,\Bb^s) = 2^{\frac{n}{2}} \sum_{\pi \in S_{n}} A[\Ba^s,\pi(1,\dots,n),\Bb^s] \,
\end{align} 
to calculate the QED Compton amplitudes. For this, we re-express $A[\Ba^s,\beta,1,\alpha,\Bb^s]$ in a minimal BCJ basis following eq.~\eqref{eq:MassiveBCJ}.
\begin{equation}
A[\Ba^s,\beta,1,\alpha,\Bb^s]
=
\sum_{\rho\in P(\{\beta\}\cup O\{\alpha\})}
D^\rho_{\beta,\alpha}\,
A[\Ba^s,1,\rho,\Bb^s] ,
\end{equation}
where \[D^\rho_{\beta,\alpha}
=
\begin{cases}
\displaystyle
\prod_{k=1}^{|\beta|}
\frac{
F^{\beta,\alpha}(1,\rho,\Bb\mid k)
}{
\tau_{a\beta_1\cdots\beta_k}
},
&
\rho\in P(\{\beta\}\cup O\{\alpha\}),
\\[1.2em]
0,
&
\text{otherwise}.
\end{cases}\]

If we use the relation in eq.~\eqref{eq:MassiveBCJ}, eq.~\eqref{eq:Photon_Compton_Perm} takes the following form:
\begin{align*}
\cA(\Ba^s,1,\dots,n,\Bb^s)&=2^{n/2}\sum_{\pi\in S_{\{1,\ldots,n\}}}
A[a^s,\pi,b^s]\\
&=
2^{n/2}\sum_{I\subseteq L}
\sum_{\beta\in S(I)}
\sum_{\alpha\in S(L\setminus I)}
\sum_{\rho\in S_L}
D^\rho_{\beta,\alpha}\,
A[\Ba^s,1,\rho,\Bb^s] ,
\end{align*}
where $L=\{2, \ldots , n\}$.
Interchanging the $\rho$-summations with the other summations, we get:
\begin{equation}
\cA(\Ba^s,1,\dots,n,\Bb^s)
=
2^{n/2} \sum_{\rho\in S_L}
\left[
\sum_{I\subseteq L}
\sum_{\beta\in S(I)}
\sum_{\alpha\in S(L\setminus I)}
D^\rho_{\beta,\alpha}
\right]
A[\Ba,1,\rho,\Bb] .
\end{equation}
By defining
\[\alpha_{\rho,I}
\equiv
\left.\rho\right|_{L\setminus I} \quad \text{and} \quad D^\rho_{\beta,\alpha_{\rho,I}} \equiv \sum_{\alpha\in S(L\setminus I)}
D^\rho_{\beta,\alpha} ,\]
we get the QED Compton amplitude:
\begin{equation}
\boxed{
\cA(\Ba^s,1,\ldots,n,\Bb^s)
=
2^{n/2}
\sum_{\rho\in S_L}
C_\rho\,
A[\Ba^s,1,\rho,\Bb^s]
} , \label{eq_QED_Compton_amplitude}
\end{equation}
\begin{flalign*}
\text{where } \quad C_\rho
=
\sum_{I\subseteq L}
\sum_{\beta\in S(I)}
D^\rho_{\beta,\left.\rho\right|_{L\setminus I}} = \sum_{I\subseteq L}
\sum_{\beta\in S(I)}
\prod_{k=1}^{|I|}
\frac{
F^{\beta,\left.\rho\right|_{L\setminus I}}
(1,\rho,\Bb\mid k)
}{
\tau_{a\beta_1\cdots\beta_k}
} 
 . &&
\end{flalign*}

To calculate the all-plus and single-minus QED Compton amplitudes, we first set the helicities of all the legs in the set $L=\{2, \ldots, n\}$ to be positive. Therefore, the position of leg $1$ stays fixed. Now, we can set the helicity of leg $1$ to be positive or negative. In both cases, we need to permute the legs inside the variables $H^{(1)}$, $Q$ and $D$ that we have defined in eq.~\eqref{eq_Convenient_variables}. We denote the quantities corresponding to the partially ordered amplitude $A[\Ba^s,1,\sigma(2,\ldots,n),\Bb^s]$ by $H^{(1)}_\sigma$, $Q_\sigma$ and $D_\sigma$. Now, setting the helicity of the leg $1$ to be positive and using the analytical form of the all-plus YM Compton amplitude in eq.~\eqref{eq_all_plus_Compton_amplitude}, we get the following all-plus QED Compton amplitude
\begin{equation}
    \cA(\Ba^s,1^+, \ldots , n^+ , \Bb^s) = 2^{n/2}\left( \sum_{\sigma \in S_{\{2,\ldots, n\}}}\frac{i \,m^2 \,C_\sigma \,Q_\sigma}{D_\sigma} \right) \,\left( \frac{\langle \Ba \Bb \rangle}{m} \right)^{2s} . \label{eq_qed_all_plus}
\end{equation}
Similarly, by setting the helicity of leg $1$ to be negative and using the analytical form of the single-minus YM Compton amplitude in eq.~\eqref{eq_single_minus_general_result}, we get the following form of the single-minus QED Compton amplitude:
\begin{align}
    &\nonumber \cA(\Ba^s,1^-, 2^+ , \ldots , n^+ , \Bb^s) \\*
    &= \nonumber \cA(\Ba^0,1^-, 2^+, \ldots , n^+ , \Bb^0) \,\left( \frac{\langle \Ba \Bb \rangle}{m} \right)^{2s} \\*
    & \qquad- i \,2^{n/2} \,\sum_{x=1}^{2s}  \sum_{\sigma \in S_L} \begin{pmatrix}
        2s \\
        x
    \end{pmatrix} m^{-2s} \,\frac{C_\sigma \,\left(H^{(1)}_\sigma\right)^{2 - x} \,Q_\sigma^{x - 1}}{D_\sigma} \,\langle \boldsymbol{ab} \rangle^{2s - x} \,(\langle \Ba 1 \rangle \langle \Bb 1 \rangle)^x . \label{eq_qed_single_minus}
\end{align}

\section{Compton Amplitudes in Gravity}\label{GR_Compton_amplitudes}

The KLT relation in ref.~\cite{Feng:2010hd} is valid only for massless gauge particles on the single-copy side and gravitons on the double-copy side. But upon adopting it for the Compton case, the KLT relation takes the following form:
\begin{equation}
 \cM(\Ba^s,1,\ldots,n,\Bb^s)
 =
 - i
 \sum_{\alpha,\beta\in S_L}
 A[\Ba^{s_\cL},\alpha,1,\Bb^{s_\cL}]\,
 \cS[\beta|\alpha]\,
 \widetilde A[\Ba^{s_\cR},\beta^T,\Bb^{s_\cR},1] ,
 \label{eq:KLTStartingPoint}
\end{equation}
with $s = s_\cL + s_\cR \ $, $L=\{2, \ldots, n\} \ $, $\beta^T$ denoting the reversed ordering of $\beta$ and the massive KLT kernel defined by
\[\cS[\beta|\alpha]
 =
 \prod_{t=1}^{n-1}
 \left(
 \tau_{a\beta_t}
 +
 \sum_{q>t}
 \Theta_\alpha(\beta_t,\beta_q)\,
 s_{\beta_t\beta_q}
 \right) ,\]
where 
\[\Theta_\alpha(\beta_t,\beta_q)
 =
 \begin{cases}
 0,
 & (\beta_t,\beta_q)\text{ has the same relative order in }
 \beta\text{ and }\alpha,
 \\[0.3em]
 1,
 & (\beta_t,\beta_q)\text{ has opposite relative order in }
 \beta\text{ and }\alpha.
 \end{cases} \]

We will write the KLT relation in eq.~\eqref{eq:KLTStartingPoint} in terms of the BCJ basis: 
\[A_\sigma^{(s)} = \{ A[\Ba^s , 1 , \sigma(2, \ldots , n), \Bb^s] \} , \quad \text{where } \sigma \in S_{\{2, \ldots , n\}} .\]

The left gauge-theory matrix is reduced by the BCJ relation in eq.~\eqref{eq:MassiveBCJ}:
\begin{equation}
 A[\Ba^{s_\cL},\alpha,1,\Bb^{s_\cL}]
 =
 \sum_{\rho\in S_L}
 D^\rho_{\alpha,\varnothing}\,A_\rho^{(s_\cL)} .
 \label{eq:FirstCopyReduction}
\end{equation}

For the right single-copy matrix, we use the KK relation, which gives
\begin{equation}
 \widetilde A[\Ba^{s_\cR},\beta^T,\Bb^{s_\cR},1]
 =
 -\sum_{r=0}^{n-1}
 \widetilde A[\Ba^{s_\cR},\gamma_r,1,\delta_r,\Bb^{s_\cR}] ,
 \label{eq:SecondCopyKK}
\end{equation}
where $\beta^T=(\gamma_r,\delta_r)$, $|\gamma_r|=r$ and $r=0,\ldots,n-1$. Now, we apply the BCJ relations in eq.~\eqref{eq:MassiveBCJ} to every term in
eq.~\eqref{eq:SecondCopyKK}.
\begin{equation}
 \widetilde A[\Ba^{s_\cR},\beta^T,\Bb^{s_\cR},1]
 =
 -
 \sum_{\sigma\in S_L}
 \left[
 \sum_{r=0}^{n-1}
 D^\sigma_{\gamma_r(\beta),\delta_r(\beta)}
 \right]
 \widetilde A_\sigma^{(s_\cR)}.
 \label{eq:SecondCopyReduction}
\end{equation}

Now, we use the single-copy matrices in eq.~\eqref{eq:FirstCopyReduction} and eq.~\eqref{eq:SecondCopyReduction} to calculate the KLT relation in eq.~\eqref{eq:KLTStartingPoint} in the chosen BCJ basis where the orderings of the legs in gauge theories are $\{\Ba, 1, \sigma(2, \ldots , n), \Bb\}$. Therefore,
\begin{equation}
 \cM(\Ba^s,1,\ldots,n,\Bb^s)
 = i \sum_{\rho,\sigma\in S_L}
 A_\rho^{(s_\cL)}\,
 \cK^{(\Ba,1,\Bb)}_{\rho\sigma}\,
 \widetilde A_\sigma^{(s_\cR)}
  ,
 \label{eq:KLTBCJBasis}
\end{equation}
with
\[\cK^{(\Ba,1,\Bb)}_{\rho\sigma}
 =
 \sum_{\alpha,\beta\in S_L}
 D^\rho_{\alpha,\varnothing}\,
 \cS[\beta|\alpha]\,
 \left[
 \sum_{r=0}^{n-1}
 D^\sigma_{\gamma_r(\beta),\delta_r(\beta)}
 \right] .\]

We can use the KLT relation in eq.~\eqref{eq:KLTBCJBasis} to calculate the all-plus and single-minus graviton Compton amplitudes using the analytical form of the YM Compton amplitudes. It is straightforward to calculate the all-plus graviton Compton amplitudes by using the all-plus YM Compton amplitudes in eq.~\eqref{eq_all_plus_Compton_amplitude} as left and right single-copy matrices by permuting the legs in the set $L=\{2,\ldots,n\}$. For the single-minus graviton Compton amplitudes, we can set the helicity of leg $1$ to be negative and permute the legs in the set $L=\{2,\ldots,n\}$, and use the analytic form of the single-minus YM Compton amplitude in eq.~\eqref{eq_single_minus_position_1} to calculate $\cM(\Ba^s,1^-,2^+,\ldots,n^+,\Bb^s)$. Thus, the all-plus graviton Compton amplitudes take the following form:
\begin{equation}
    \cM(\Ba^s, 1^+ , \ldots , n^+ , \Bb^s) = \cM(\Ba^0, 1^+ , \ldots , n^+ , \Bb^0) \left( \frac{\langle \Ba \Bb \rangle}{m} \right)^{2s} , \label{eq_all_plus_graviton_Compton}
\end{equation}
\begin{flalign*}
    \text{where} \qquad \cM(\Ba^0, 1^+ , \ldots , n^+ , \Bb^0) = - i \, m^4 \left(\sum_{\rho,\sigma\in S_{\{2,\ldots,n\}}}
 \frac{Q_\rho}{D_\rho}\,
 \cK^{(\Ba,1,\Bb)}_{\rho\sigma}\,
 \frac{Q_\sigma}{D_\sigma}\right) . &&
\end{flalign*}
And the single-minus graviton Compton amplitude
\begin{align}
    &\boxed{\begin{aligned}
    &\cM(\Ba^s, 1^- , 2^+ , \ldots , n^+ , \Bb^s)\\
&= {}\mathcal M_0\,m^{-2s}\langle{\Ba \Bb}\rangle^{2s} +
\sum_{x=\cL,\cR}\sum_{\rho}
\sum_{\ell=1}^{2s_x}
\binom{2s_x}{\ell}
\mathcal M^{{}x}_{\rho,\ell}\,
m^{-2s}\langle \Ba \Bb \rangle^{2s-\ell}(\langle\Ba 1\rangle\langle\Bb 1\rangle)^\ell \\
&+
\sum_{\rho,\sigma}
\sum_{\ell=1}^{2s_\cL}
\sum_{r=1}^{2s_\cR}
\binom{2s_\cL}{\ell}
\binom{2s_\cR}{r}
\mathcal M^{{}\cL\cR}_{\rho\sigma,\ell r}\,
m^{-2s}\langle{\Ba \Bb}\rangle^{2s-\ell-r}(\langle\Ba 1\rangle\langle\Bb 1\rangle)^{\ell+r} \\
&=  \sum_{k=0}^{2s} m^{-2s}\,\mathcal{F}_{2s,k} \,\langle{\Ba \Bb}\rangle^{2s-k} \,(\langle\Ba 1\rangle\langle\Bb 1\rangle)^k
\end{aligned}}, \label{eq_single_minus_graviton_Compton}
\end{align}
where $\rho, \sigma \in S_{\{ 2, \dots, n\}} \ $; $s=s_\cL+s_\cR \ $; and the $\mathcal M$-s are
\[\begin{aligned}
\mathcal{F}_{2s,k}&=\mathcal M_0\,\delta_{k , 0} +
\sum_{x=\cL,\cR}\sum_{\rho}
\sum_{\ell=1}^{2s_x}
\binom{2s_x}{\ell}
\mathcal M^{{}x}_{\rho,\ell}\, \delta_{k, \ell}\\
&\quad +
\sum_{\rho,\sigma}
\sum_{\ell=1}^{2s_\cL}
\sum_{r=1}^{2s_\cR}
\binom{2s_\cL}{\ell}
\binom{2s_\cR}{r}
\mathcal M^{{}\cL\cR}_{\rho\sigma,\ell r}\, \delta_{k,\ell + r} ,\\
    \mathcal \cM_0 &= i \,\sum_{\rho,\sigma}
A^{(1)}_{0,\rho}\,
\cK^{(\Ba,1,\Bb)}_{\rho\sigma}\,
A^{(1)}_{0,\sigma} ,\\
\mathcal M^{{}\cL}_{\rho,\ell}
&= 
\frac{Q_\rho^{\ell-1} \left(H_\rho^{(1)}\right)^{2-\ell}}{D_\rho}
\sum_\sigma \cK^{(\Ba,1,\Bb)}_{\rho\sigma}A^{(1)}_{0,\sigma} ,\\
\mathcal M^{{}\cR}_{\sigma,r}
&=
\frac{Q_\sigma^{r-1} \left(H_\sigma^{(1)}\right)^{2-r}}{D_\sigma}
\sum_\rho A^{(1)}_{0,\rho}\cK^{(\Ba,1,\Bb)}_{\rho\sigma} ,\\
\mathcal M^{{}\cL\cR}_{\rho\sigma,\ell r}
&= -i \,
\left( \frac{\left(H_\rho^{(1)}\right)^{2-\ell}Q_\rho^{\ell-1}}{D_\rho} \cK^{(\Ba,1,\Bb)}_{\rho\sigma}\frac{\left(H_\sigma^{(1)}\right)^{2-r}Q_\sigma^{r-1}}{D_\sigma} \right) , \\
A_{0,\sigma}^{(1)} &= A[\Ba^0, 1^-, \sigma(2^+,\ldots, n^+), \Bb^0] .
\end{aligned}
\]

\section{Classical Compton Amplitudes with Exponentiated Soft Factors}\label{sec_classical_Compton}
In this section we present the YM Compton amplitudes with exponentiated soft factors \cite{Guevara:2018wpp, Aoude:2020onz}, which can be further utilised to compute the QED and graviton Compton amplitudes with exponentiated soft factors using the machinery in sec.~\ref{QED_Compton_amplitudes} and sec.~\ref{GR_Compton_amplitudes}, respectively. The exponentiated soft factors are classical and capture the information about massive spin, whereas the rest of the amplitude stays quantum. Upon taking the heavy-mass limit, these amplitudes give the classical massive spinning Compton amplitudes at different spin orders. The classical spinning amplitudes can be written using the ring-radius vector $\mathfrak{a}^\mu = S^\mu / {\bar{m}}$, where $S^\mu$ is the spin vector.
\begin{align*}
    & S^{\mu\nu} = \epsilon^{\mu\nu\rho\sigma} p_\rho \mathfrak{a}_\sigma \implies \mathfrak{a}_{\lambda} = \frac{1}{2 {p}^2} \epsilon_{\lambda\mu\nu\rho} S^{\mu\nu} p^{\rho} ,
\end{align*}
where $p^\mu = ( \, p_b^\mu - p_a^\mu \, )/2 = \bar{m} v $ is the average momentum, $\bar{m}^2 = m^2 - s_{12\ldots n}/4$, and $v$ is the average velocity of the massive particle. The spin tensor $S^{\mu\nu}$ satisfies $S^{\mu\nu} p_\mu = 0$ and the spin vector $S^\mu$ satisfies $S^\mu p_\mu = 0$.

\subsection{All-Plus HPET Compton Amplitudes}

Ref.~\cite{Aoude:2020onz} presents the all-plus Compton amplitude in the \textit{on-shell heavy particle effective theory} (HPET) formalism. 
\begin{equation}
    A_{HPET}[\Ba^s, 1^+, \ldots , n^+, \Bb^s] = A[\Ba^0, 1^+, \ldots , n^+, \Bb^0] \,e^{p_{12\ldots n} \cdot \mathfrak{a}} , \label{eq_all_plus_HPET}
\end{equation}
Here, $e^{p_{12\ldots n} \cdot \mathfrak{a}}$ is the exponentiated soft factor and $A[\Ba^0, 1^+, \ldots , n^+, \Bb^0]$ is the scalar Compton amplitude:
\[ A[\Ba^0, 1^+, \ldots , n^+, \Bb^0] = i \,\frac{m^2 \,Q_n}{D_n} .\]
Following eq.~\eqref{eq_qed_all_plus}, we get the following form of the all-plus QED Compton amplitude in the on-shell HPET formalism:
\begin{equation}
    \cA_{HPET} (\Ba^s, 1^+ , \ldots , n^+ , \Bb^s) = \cA (\Ba^0, 1^+ , \ldots , n^+ , \Bb^0) \,e^{p_{12\ldots n} \cdot \mathfrak{a}} ,
\end{equation}
\begin{flalign*}
    \text{where} \qquad \cA (\Ba^0, 1^+ , \ldots , n^+ , \Bb^0) = 2^{n/2}\left( \sum_{\sigma \in S_{\{2,\ldots, n\}}}\frac{i \,m^2 \,C_\sigma \,Q_\sigma}{D_\sigma} \right) ; &&
\end{flalign*}
and following eq.~\eqref{eq_all_plus_graviton_Compton}, we get the all-plus graviton Compton amplitude in the on-shell HPET formalism:
\begin{equation}
    M_{HPET}(\Ba^s, 1^+ , \ldots , n^+ , \Bb^s) = M(\Ba^0, 1^+ , \ldots , n^+ , \Bb^0) \,e^{p_{12\ldots n} \cdot \mathfrak{a}} ,
\end{equation}
\begin{flalign*}
    \text{where} \qquad M(\Ba^0, 1^+ , \ldots , n^+ , \Bb^0) = - i \, m^4 \left(\sum_{\rho,\sigma\in S_{\{2,\ldots,n\}}}
 \frac{Q_\rho}{D_\rho}\,
 \cK^{(\Ba,1,\Bb)}_{\rho\sigma}\,
 \frac{Q_\sigma}{D_\sigma}\right) . &&
\end{flalign*}

\subsection{Single-Minus HPET Compton Amplitudes}

Before presenting the single-minus Compton amplitudes in the on-shell HPET formalism, let us set $ R=|j\rangle\langle j|$ and let $R_\Mx$ act on slot $\Mx$ of the $N$-fold spin-$\tfrac12$ tensor product. Since $\langle j j \rangle=0$, one has
\begin{equation}
 R_\Mx^2=0,
 \qquad
 [R_\Mx,R_\My]=0
 \quad (\Mx\neq \My).
\end{equation}
We further define the normalised symmetrised insertion
\begin{align}
 \nonumber& \mathcal R_k
 =
 \frac{1}{\binom Nk}
 \sum_{\Mx_1<\cdots<\Mx_k}
 R_{\Mx_1}\cdots R_{\Mx_k},
 \qquad
 \hat T=\sum_{\Mx=1}^{N}R_\Mx,
 \qquad
 \mathcal R_0=\mathbb I ,\\*
 & \hat T^k
 =
 k!\sum_{\Mx_1<\cdots<\Mx_k}
 R_{\Mx_1}\cdots R_{\Mx_k}
 =
 \frac{N!}{(N-k)!}\mathcal R_k . \label{eq_dyad_relations}
\end{align}
Consequently, we get
\begin{equation}
 \mathcal R_k=\frac{(N-k)!}{N!}\hat T^k ,
 \qquad 0\leq k\leq N.
 \label{eq:exact-insertion-identity}
\end{equation}
With the $\mathbb{SL}(2,\mathbb{C})$ representation of $\hat{\mathfrak{a}}_{1/2}$ 
\[\hat{\mathfrak{a}}_{1/2}^{\mu} =\frac{\sigma^\mu(v\cdot\bar\sigma) -(v\cdot\sigma)\bar\sigma^\mu}{4\bar m} ,\]
the total insertion is
\[\hat{T}
 =
 \langle j | {\boldsymbol{p}} \, \hat{{\mathfrak{a}}}_{s} | j \rangle .\]
 Now, let us assume $P = -p_a$. Therefore, following our conventions, $| \Ba \rangle = - | \mathbf{P} \rangle \ .$ Now, for further convenience, we set
\begin{equation}
 X=\frac{\langle \Ba \Bb \rangle}{m} = \frac{\langle \Bb \boldsymbol P\rangle}{m} ,
 \qquad
 Y= \frac{\langle \Ba j \rangle \langle \Bb j \rangle}{m} = \frac{\langle \Bb j \rangle \langle j \boldsymbol P\rangle}{m} .
\end{equation}
Therefore, using the multiple dyad insertion relation in eq.~\eqref{eq_dyad_relations}, we get
\begin{equation}
 X^{N-k}Y^k
 =
 \frac{(N-k)!}{N!}\frac{1}{m^N}
 \langle \Bb|^{\otimes N}
 \hat T^k
 |\boldsymbol P\rangle^{\otimes N} ,
 \label{eq:exact-monomial-operator}
\end{equation}
using the convention of symmetrised $\operatorname{SU}(2)$ indices.

To expose the common-velocity HPET spin dependence, both external
states in eq.~\eqref{eq:exact-monomial-operator} must also be transported to $v$. Upon using the $\mathbb{SL}(2,\mathbb{C})$ representation of $\hat{\mathfrak{a}}_{1/2}$, at the leading order in the soft expansion, we obtain
\begin{align*}
    & \langle \Bb | = \langle \Bb_v | \left( \mathbbm{1} + \frac{p_{12\ldots n} \cdot \hat{\mathfrak{a}}_{1/2}}{2} + \cO(\hbar^2)\right) ; \\*
    & | \mathbf{P} \rangle = \left( \mathbbm{1} + \frac{p_{12\ldots n} \cdot \hat{\mathfrak{a}}_{1/2}}{2} + \cO(\hbar^2)\right)|\mathbf{P}_v \rangle .
\end{align*}
Now, we use the following finite-spin leading-multipole prescription
\begin{equation}
 \mathfrak C_N[X^{N-k}Y^k]
 =
 \frac{(N-k)!}{N!}\,
 \langle j | {\boldsymbol{p}} \, {{\mathfrak{a}}} | j \rangle^k E_{N-k}(p_{12\ldots n} \cdot \mathfrak{a}) ,
 \qquad \text{where }
 E_\ell(z)=\sum_{h=0}^{\ell}\frac{z^h}{h!} .
 \label{eq:multipole-prescription}
\end{equation}
Here, we have retained the symmetrised total-spin multipoles and replaced $\hat{{\mathfrak{a}}}_{s}$ by the classical spin vector ${{\mathfrak{a}}}$. The coefficient of $\langle j | {\boldsymbol{p}} \, {{\mathfrak{a}}} | j \rangle^k (p_{12\ldots n} \cdot \mathfrak{a})^h$ can be obtained from the distinct-slot counting:
\begin{equation*}
 \frac{\binom{N-k}{h}}
 {(N)_{\underline{k+h}}}
 =
 \frac{1}
 {(N)_{\underline{k}}h!} ,
 \qquad \text{where }
 (N)_{\underline{k}}
 =
 \frac{N!}{(N-k)!} .
\end{equation*}
Therefore, using eq.~\eqref{eq:multipole-prescription}, we get
\begin{equation}
 \mathfrak C_N[(X+f \, Y)^N]
 =
 E_N(p_{12\ldots n} \cdot \mathfrak{a} + f \, \langle j | {\boldsymbol{p}} \, \mathfrak{a} | j \rangle)
 =
 \left[e^{p_{12\ldots n} \cdot \mathfrak{a} + f \, \langle j | {\boldsymbol{p}} \, \mathfrak{a} | j \rangle}\right]_{\leq \mathfrak{a}^N}
  ,
 \label{eq:finite-generating-relation}
\end{equation}
for a spin-independent parameter $f$. Here $[\cdots]_{\leq \mathfrak{a}^N}$ truncates by total degree in $\mathfrak{a}^\mu$.

Using the relation in eq.~\eqref{eq:finite-generating-relation} in eq.~\eqref{eq_single_minus_general_result} and taking the infinite-spin limit, we get the single-minus on-shell HPET YM Compton amplitude.
\begin{align}
   \boxed{\begin{aligned}
        & A_{HPET}[\Ba^s, 1^+, \ldots , j^- , \ldots , n^+, \Bb^s] \\
    &=  e^{p_{12\ldots n} \cdot \mathfrak{a}}\left(A[\Ba^0, 1^+, \ldots , j^- , \ldots , n^+, \Bb^0] \,- i \,\frac{\left(H_n^{(j)}\right)^2}{D_n \,Q_n}  \left(e^{ w^{(j)} \cdot \mathfrak{a}} - 1 \right)\right)
   \end{aligned}} , \label{eq_single_minus_HPET}
\end{align}
\begin{flalign*}
    \text{where} \quad j \in \{1,2, \ldots, n\} \,\text{ and } \,\left(w^{(j)}\right)^\mu = \frac{Q_n}{H_n^{(j)}} \langle j | \slashed{\boldsymbol p} \gamma^\mu | j\rangle . &&
\end{flalign*}
Upon the expansion of the exponential terms in spin orders, it is evident that eq.~\eqref{eq_single_minus_HPET} leads to a spurious singularity-free form up to quadratic order in spin.

As in the YM case, we can use eq.~\eqref{eq:finite-generating-relation} and eq.~\eqref{eq_qed_single_minus} to get the single-minus QED Compton amplitude in the on-shell HPET formalism.
\begin{align}
    \boxed{\begin{aligned}
        &\cA_{HPET}(\Ba^s,1^-, 2^+ , \ldots , n^+ , \Bb^s) \\
    &=  e^{p_{12\ldots n} \cdot \mathfrak{a}} \left(\cA(\Ba^0,1^-, 2^+, \ldots , n^+ , \Bb^0) \,- i \,2^{n/2}   \sum_{\sigma \in S_L}  \frac{C_\sigma \,\left(H^{(1)}_\sigma\right)^{2}}{D_\sigma \,Q_\sigma}  (e^{w^{(1)}_\sigma \cdot \mathfrak{a}} -1 ) \right)
    \end{aligned}} , \label{eq_qed_single_minus_HPET}
\end{align}
\begin{flalign*}
    \text{where}  \,L = {\{2,3,\ldots , n \}} \, \text{ and } \, \left(w^{(1)}_\sigma \right)^\mu = \frac{Q_\sigma}{H_\sigma^{(1)}} \langle 1 | \slashed{\boldsymbol p} \gamma^\mu | 1\rangle . &&
\end{flalign*}
The amplitude in eq.~\eqref{eq_qed_single_minus_HPET} is also valid up to quadratic order in spin. At higher orders in spin, this amplitude needs further treatment via the addition of appropriate contact terms.

Now, to derive the single-minus graviton Compton amplitude in the on-shell HPET formalism, we first take the exact quantum graviton Compton amplitude in eq.~\eqref{eq_single_minus_graviton_Compton}, which is obtained using the KLT relations, then apply the total-spin multipole projection in eq.~\eqref{eq:multipole-prescription}, and finally rewrite it using weighted auxiliary exponentials. We have presented this derivation in app.~\ref{App_exp_rep_single_minus_GR}. The single-minus graviton Compton amplitude in the on-shell HPET formalism takes the following form:
\begin{equation}
 \boxed{
 \begin{aligned}
 & M_{HPET}(\Ba^s, 1^- , 2^+ , \ldots , n^+ , \Bb^s) \Bigg{|}_{\leq N} \\
 &=  \Bigg[ e^{p_{12\ldots n}\cdot \mathfrak{a}} \sum_{k=0}^N \frac{(N-k)!}{N!} \, \mathcal{F}_{N,k} \,  \langle 1|{\boldsymbol p}\,\mathfrak{a}|1 \rangle^k \Bigg]_{\leq \mathfrak{a}^N}\\
  &= \Bigg[
 \,i \,e^{p_{12\ldots n}\cdot \mathfrak{a}}
 \,\sum_{\vartheta=0}^{2N}\varpi_\vartheta
 \sum_{\rho,\sigma} 
 \left(\xi^{(1)}_\rho (\lambda_\vartheta)\right) \,\cK^{(\Ba,1,\Bb)}_{\rho\sigma} \,
 \left(\xi^{(1)}_\sigma (1-\lambda_\vartheta)\right)
 \Bigg]_{\leq \mathfrak{a}^N} 
 \end{aligned}}, \label{eq_single_minus_GR_Compton_HPET}
\end{equation}
\begin{align*}
    & \text{where} \,N_\cL = 2 s_\cL , \quad N_\cR = 2 s_\cR , \quad N = N_\cL + N_\cR ,\\*[0.8em]
    & \quad \omega = e^{\frac{2\pi i}{2N+1}},\quad 
 \varpi_\varrho  =
 \frac{\omega^{-\varrho N_\cR}(1+\omega^\varrho )^N}
 {(2N+1)\binom N{N_\cR}} , \\*[0.8em]
    & \lambda_\varrho =\frac{1}{1+\omega^\varrho } ,\qquad \xi^{(j)}_\rho (\lambda)  = A^{(j)}_{0,\rho}
 -
 i\frac{(H_\rho^{(j)})^2}{D_\rho Q_\rho}
 \left(e^{\lambda \, w^{(j)}_\rho \cdot \mathfrak{a}}-1\right) , \\*[0.8em]
    & \qquad
 \left(w^{(j)}_\rho\right)^\mu  =  \frac{Q_\rho}{H_\rho^{(j)}}
 \langle j|\slashed{\boldsymbol p}\,\gamma^\mu|j \rangle .
\end{align*}
The amplitude in eq.~\eqref{eq_single_minus_GR_Compton_HPET} has been truncated at spin order $N$ \footnote{We also observe that taking the infinite-spin limit ($N \to \infty$) and setting $| N_\cL - N_\cR | \in \{0, 1\}$ yields the following relation:
\[\begin{aligned}
&M(\Ba , 1^- , 2^+ , \ldots , n^+ , \Bb) = i \, \sum_{\rho, \sigma } A^{(1)}_\rho \left({\mathfrak{a}}/{2}\right) \,\cK^{(\Ba,1,\Bb)}_{\rho\sigma}\,A^{(1)}_\sigma \left({\mathfrak{a}}/{2}\right) , \\
&\text{where }\,A^{(1)}_\rho \left({\mathfrak{a}}\right) = A_{HPET} [\Ba , 1^- , \rho \left(2^+ , \ldots , n^+ \right), \Bb] .
\end{aligned}\] This relation leads to the correct three- and four-point relation in the single-minus helicity sector. But the exact \textit{black hole perturbation theory} (BHPT) matching of this amplitude at five points and higher multiplicities is yet to be verified.}. We note that this amplitude has been derived using finite-spin truncation, not by using the infinite-spin limit. This amplitude is valid for $N \leq 4$ with $N_\cL, N_\cR \in \{0,1,2\}$. For higher-spin modification, the amplitude requires further addition of appropriate contact terms for the treatment of the spurious singularities that are not artefacts of the calculation but features of the theory itself.

Upon taking the heavy-mass limit, the on-shell HPET amplitudes with exponentiated soft factors in eq.~\eqref{eq_all_plus_HPET} and eq.~\eqref{eq_single_minus_HPET} reduce to amplitudes in heavy quark effective theory (HQET) \cite{Georgi:1990um, Bodwin:1994jh, Neubert:1996wg}. The QED and graviton Compton amplitudes calculated in this formalism in the heavy-mass limit reduce to classical Compton amplitudes \cite{Bjerrum-Bohr:2023jau, Bjerrum-Bohr:2023iey, Vazquez-Holm:2025ztz} with massive spinning objects in $\sqrt{\mathrm{Kerr}}$ and $\mathrm{Kerr}$, respectively.

\section{Conclusion}\label{sec_conclusion}

The main result of this paper is the all-multiplicity single-minus spinor-helicity Yang--Mills Compton amplitude formula with minimal coupling in eq.~\eqref{eq_single_minus_general_result}, which is far more compact than its covariant $D$-dimensional counterpart. Parity conjugation therefore covers the all-minus and single-plus sectors at all multiplicities. The form presented in eq.~\eqref{eq_single_minus_general_result} is manifestly free of spurious singularities and valid for a range of massive spins: $s \leq 1$. This result extends the AHH amplitudes \cite{Arkani-Hamed:2017jhn} to the all-multiplicity single-minus sector. These amplitudes are the exact tree-level amplitudes. We have not imposed any special limit, such as soft, collinear, classical/heavy-mass limit, etc. That being said, it is fairly straightforward to study the structure of this amplitude in different relevant limits. An immediate extension of this work will be the computation of double-minus Compton amplitudes at six points and beyond.

The single-minus Compton amplitudes in both QED (see sec.~\ref{QED_Compton_amplitudes}) and gravity (see sec.~\ref{GR_Compton_amplitudes}) inherit a similar spin-exponentiation structure from the single-minus YM Compton amplitudes discussed in this paper. This can be seen because of the permutation sum construction of QED Compton amplitudes and the KLT construction of graviton Compton amplitudes. One can use BCFW to calculate all the Compton amplitudes in gravity to observe the universal spin structures. But the rapid growth of BCFW channels\footnote{Upon shifting the two adjacent massless gluon legs, the number of BCFW channels for a partially ordered YM Compton amplitude calculation grows linearly. More specifically,
\[|\{j_{\mathrm{YM}}\}| \leq (n-1) , \quad \text{for an } (n+2) \text{-point partially ordered YM Compton amplitude.}\]

For QED and GR, the number of BCFW channels grows exponentially. Upon choosing the massless-massless BCFW shift to calculate an $(n+2)$-point Compton amplitude,
\begin{align*}
    & |\{j_{\mathrm{QED}}\}| \leq 2^{n-1} , \quad \text{in QED} ; \\*
     & |\{j_{\mathrm{GR}}\}| \leq 2^{n} - 2 , \quad \text{in GR} .
\end{align*}} for amplitudes in abelian theories makes the BCFW recursion method computationally very expensive. By contrast, the permutation-sum method for QED Compton amplitudes and the KLT construction for graviton Compton amplitudes can potentially be computationally much more efficient.

The all-multiplicity tree-level graviton Compton amplitudes in all-plus and single-minus sectors are important ingredients for various gravitational scattering processes in the post-Minkowskian expansion, e.g., higher post-Minkowskian gravitational waveforms \cite{Brandhuber:2023hhy, Herderschee:2023fxh, Georgoudis:2023lgf, Bini:2023fiz, Georgoudis:2023eke, Bini:2024rsy, Alessio:2024wmz, Georgoudis:2024pdz, Brunello:2025eso}, black hole binary scattering \cite{Bern:2019nnu, Bern:2019crd, Cheung:2020gyp, Kalin:2020fhe, Bjerrum-Bohr:2021din, Brandhuber:2021eyq, DiVecchia:2021bdo, Herrmann:2021lqe, Herrmann:2021tct, Bern:2020buy, FebresCordero:2022jts, Akpinar:2024meg, Akpinar:2025bkt, Bjerrum-Bohr:2026fhx, Damour:2020tta, Mogull:2020sak, Jakobsen:2021smu, Jakobsen:2021lvp, Jakobsen:2022fcj, Jakobsen:2022psy, Bern:2021dqo, Bern:2021yeh, Dlapa:2021npj, Dlapa:2021vgp, Khalil:2022ylj, Dlapa:2025biy, Bini:2024tft, Jakobsen:2023ndj, Jakobsen:2023hig, Jakobsen:2023pvx, Driesse:2024xad, Driesse:2026qiz, Bern:2024adl, Driesse:2024feo}, as well as loop corrections to the higher-point Compton amplitudes themselves via the generalised unitarity method \cite{Bern:1994zx, Bern:1994cg, Bern:1997sc, Britto:2004nc}. There is evidence \cite{Guevara:2018wpp, Chung:2018kqs, Guevara:2019fsj, Chung:2019duq, Bern:2019crd} that our results can potentially lead to more efficient computations of spin corrections in different gravitational scattering processes, compared with more commonly used computations that utilise $D$-dimensional tree amplitudes. As discussed in sec.~\ref{sec_classical_Compton}, the heavy-mass limit of the on-shell HPET YM Compton amplitudes directly leads to the HQET amplitudes upon restricting the massive legs to be fermionic. The heavy-mass limit of the on-shell HPET QED and graviton Compton amplitudes gives the spinning classical Compton amplitudes which may serve as building blocks of scattering processes in $\sqrt{\mathrm{Kerr}}$ and $\mathrm{Kerr}$, respectively.

In gravity, it would also be important to compare higher-point amplitudes with the nonlinear source terms appearing in higher-order, gauge-invariant black-hole perturbation theory \cite{Garat:1999vr, Campanelli:1998jv, Spiers:2023mor, Spiers:2023cip}. Such a comparison could also link amplitude-based observables to nonlinear tidal responses \cite{Riva:2023rcm, Iteanu:2024dvx, Combaluzier-Szteinsznaider:2024sgb, Parra-Martinez:2025bcu}.

It will be extremely interesting and relevant to determine a general form of all-multiplicity single-minus Compton amplitudes for general massive higher-spin particles, for $s > 1$ in gauge theory and $s > 2$ in gravity. This would require adding contact terms \cite{Ochirov:2022nqz, Cangemi:2023ysz, Cangemi:2022bew, Cangemi:2023bpe,Kumar:2025znu} that eliminate spurious poles. But such contact terms are not unique and depend on the theory (e.g., Kerr black hole physics). In principle, one can construct a general ansatz for the Compton amplitudes and impose the conditions they are expected to satisfy. The formalisms of chiral Lagrangians and massive higher-spin symmetry \cite{Ochirov:2022nqz, Cangemi:2023ysz, Cangemi:2022bew, Cangemi:2023bpe} may provide useful tools for this purpose, enabling the computation of gravitational observables involving higher-spin effects.


\acknowledgments
R.D. is grateful to Mao Zeng, Rafael Aoude, Yilber Fabian Bautista and Giuseppe De Laurentis for important discussions regarding this project. R.D.\ is supported by a PhD studentship funded by the U.K. Royal Society through Grant URF\textbackslash{}R\textbackslash{}251022. For the purpose of open access, the author has applied a Creative Commons Attribution (CC BY) license to any Author Accepted Manuscript version arising from this submission.


\appendix

\section{Three- and Four-Point Yang--Mills Compton Amplitudes}\label{app_3and4pt_Compton}
We present the three- and four-point amplitudes which are compatible with the form mentioned in eq.~\eqref{eq_all_plus_Compton_amplitude} and eq.~\eqref{eq_single_minus_general_result}.

The three-point gluon Compton amplitudes are as follows:
\begin{align}
    &\begin{aligned}
        & A[\Ba^s , 1^+ , \Bb^s] = i \,\frac{\langle \eta | \Ba | 1]}{\langle \eta 1 \rangle} \,\left( \frac{\langle \boldsymbol{a b} \rangle}{m} \right)^{2s} ; \\
        & A[\Ba^s , 1^- , \Bb^s] = i \,\frac{\langle 1 | \Ba | \eta]}{[1 \eta]} \,\left( \frac{[ \boldsymbol{a b} ]}{m} \right)^{2s} = i \,\frac{\langle 1 | \Ba | \eta]}{[1 \eta]} \left( \frac{\langle \boldsymbol{a b} \rangle}{m} + \frac{[ 1 \eta ]}{m  \langle 1 | \Ba | \eta]  } \langle \Ba 1 \rangle \langle \Bb 1 \rangle \right)^{2s} . 
    \end{aligned} \label{eq_three_point_YM_Compton}
\end{align}

The three-point plus helicity Compton amplitude can be cast in the same structure as the amplitudes in eq.~\eqref{eq_all_plus_Compton_amplitude}.
\begin{align}
    A[\Ba^s , 1^+ , \Bb^s] = i \,\frac{m^2 \,Q_1}{D_1} \left( \frac{\langle \boldsymbol{a b} \rangle}{m} \right)^{2s} , \label{eq_three_point_plus_Compton_amplitude}
\end{align}
\begin{flalign*}
    \text{as } \qquad \frac{\langle \eta | \Ba | 1]}{\langle \eta 1 \rangle} = m^2 \frac{[\eta 1]}{\langle 1 | \Ba | \eta ]} = - \frac{m^2}{x^-} = x^+ . &&
\end{flalign*}

If we binomially expand the three-point minus helicity Compton amplitude, we get:
\begin{align}
     A[\Ba^s , 1^- , \Bb^s] &\nonumber = A[\Ba^0 , 1^- , \Bb^0] \,\left( \frac{\langle \boldsymbol{a b} \rangle}{m} \right)^{2s} \\*
     & \qquad- i \,\sum_{\ell=1}^{2s} \begin{pmatrix}
        2s \\
        \ell
    \end{pmatrix} m^{-2s} \frac{ \left(H_1^{(1)}\right)^{2-\ell} \,Q_1^{\ell-1}}{D_1} \,\langle \boldsymbol{a b} \rangle^{2s-\ell} \left( \langle \Ba 1 \rangle \langle \Bb 1 \rangle \right)^{\ell} , \label{eq_three_point_minus_Compton_amplitude}
\end{align}
\begin{flalign*}
    \text{where } & A[\Ba^0 , 1^- , \Bb^0] =  i \,\frac{\langle 1 | \Ba | \eta]}{[1 \eta]} = i \,x^- . &&
\end{flalign*}

One can calculate the four-point Compton amplitudes using the three-point Compton amplitudes in eq.~\eqref{eq_three_point_plus_Compton_amplitude} and eq.~\eqref{eq_three_point_minus_Compton_amplitude} through BCFW recursion. The all-plus four-point Compton amplitude obeys the same form mentioned in eq.~\eqref{eq_all_plus_Compton_amplitude}.
\begin{align}
    A[\Ba^s , 1^+ , 2^+ , \Bb^s] & = i \,\frac{m^2 \,Q_2}{D_2} \,\left( \frac{\langle \boldsymbol{a b} \rangle}{m} \right)^{2s} .
\end{align}
As mentioned previously, a straightforward BCFW calculation also leads to the same form of the single-minus four-point Compton amplitudes in eq.~\eqref{eq_single_minus_general_result}. We show that the following well-known forms of four-point single-minus Compton amplitudes
\begin{align}
    & A[\boldsymbol{a}^s,1^-,2^+,\boldsymbol{b}^s]= i \, \frac{\langle 1 | \boldsymbol{a} | 2 ]^{2-2s}}{\tau_{a1}\,s_{12}}\big(\langle \boldsymbol{a}1 \rangle [\boldsymbol{b}2]+ \langle\boldsymbol{b}1 \rangle [\boldsymbol{a}2] \big)^{2s} ,\label{eq:ym-four-point-negative_position_1} \\*
        & A[\boldsymbol{a}^s,1^+,2^-,\boldsymbol{b}^s]= i \, \frac{[1 | \boldsymbol{a} | 2 \rangle^{2-2s}}{\tau_{a1}\,s_{12}}\big(\langle \boldsymbol{a}2 \rangle [\boldsymbol{b}1]+ \langle\boldsymbol{b}2 \rangle [\boldsymbol{a}1] \big)^{2s} ,\label{eq:ym-four-point-negative_position_2}
\end{align}
are equivalent to the four-point single-minus Compton amplitudes that we get from eq.~\eqref{eq_single_minus_general_result}. To show this, we use the following relations \footnote{We prove eq.~\eqref{eq:spin_structure_position_1} using the Schouten identity: $\langle \Ba \Bb \rangle \langle 1 | = - \langle 1 \Ba \rangle \langle \Bb | - \langle \Bb 1 \rangle \langle \Ba |$ and momentum conservation: $p_a = - p_{12b}$ .
\begin{align*}
& \frac{\langle \boldsymbol{a}\boldsymbol{b}\rangle}{m}
+ \frac{\langle \boldsymbol{a}1\rangle
      \langle \boldsymbol{b}1\rangle[12]}
     {m\langle 1|\boldsymbol{a}|2]} = 
\frac{\langle \boldsymbol{a}\boldsymbol{b}\rangle
      \langle 1|\boldsymbol{a}|2]
      + \langle \boldsymbol{a}1\rangle
        \langle \boldsymbol{b}1\rangle[12]}
     {m\langle 1|\boldsymbol{a}|2]} \\
    & = 
\frac{
-\langle 1\boldsymbol{a}\rangle
 \langle \boldsymbol{b}|\boldsymbol{a}|2]
-\langle \boldsymbol{b}1\rangle
 \langle \boldsymbol{a}|\boldsymbol{a}|2]
+\langle \boldsymbol{a}1\rangle
 \langle \boldsymbol{b}1\rangle[12]}
{m\langle 1|\boldsymbol{a}|2]}
\\
&= 
\frac{
\langle 1\boldsymbol{a}\rangle
\langle \boldsymbol{b}|(1+\boldsymbol{b})|2]
+ m\langle \boldsymbol{b}1\rangle[\boldsymbol{a}2]
+ \langle \boldsymbol{a}1\rangle
   \langle \boldsymbol{b}1\rangle[12]}
{m\langle 1|\boldsymbol{a}|2]} =
\frac{
\bigl(
\langle \boldsymbol{a}1\rangle[\boldsymbol{b}2]
+ \langle \boldsymbol{b}1\rangle[\boldsymbol{a}2]
\bigr)}{\langle 1|\boldsymbol{a}|2]} .
\end{align*}
Similarly, we prove eq.~\eqref{eq:spin_structure_position_2} using the Schouten identity: $\langle \Ba \Bb \rangle \langle 2 | = - \langle 2 \Ba \rangle \langle \Bb | - \langle \Bb 2 \rangle \langle \Ba |$ and momentum conservation: $p_a = - p_{12b}$ .
\begin{align*}
& \frac{\langle \boldsymbol{a}\boldsymbol{b}\rangle}{m}
- 
\frac{\langle \boldsymbol{a}2\rangle
      \langle \boldsymbol{b}2\rangle[12]}
     {m \langle 2|\boldsymbol{a}|1]} = \frac{\langle \boldsymbol{a}\boldsymbol{b}\rangle
      \langle 2|\boldsymbol{a}|1]
      -\langle \boldsymbol{a}2\rangle
       \langle \boldsymbol{b}2\rangle[12]}
     {m \langle 2|\boldsymbol{a}|1]} \\
    & = \frac{
-\langle 2\boldsymbol{a}\rangle
 \langle \boldsymbol{b}|\boldsymbol{a}|1]
-\langle \boldsymbol{b}2\rangle
 \langle \boldsymbol{a}|\boldsymbol{a}|1]
-\langle \boldsymbol{a}2\rangle
 \langle \boldsymbol{b}2\rangle[12]}
{m \langle 2|\boldsymbol{a}|1]}
\\
&= 
\frac{
\langle 2\boldsymbol{a}\rangle
\langle \boldsymbol{b}|(\boldsymbol{b}+2)|1]
-\langle \boldsymbol{b}2\rangle
 \langle \boldsymbol{a}|\boldsymbol{a}|1]
-\langle \boldsymbol{a}2\rangle
 \langle \boldsymbol{b}2\rangle[12]}
{m \langle 2|\boldsymbol{a}|1]} = 
\frac{
\bigl(
\langle \boldsymbol{a}2\rangle[\boldsymbol{b}1]
+\langle \boldsymbol{b}2\rangle[\boldsymbol{a}1]
\bigr)}
{\langle 2|\boldsymbol{a}|1]} .
\end{align*}}

\begin{align}
    & \frac{
\langle \boldsymbol{a}1\rangle[\boldsymbol{b}2]
+ \langle \boldsymbol{b}1\rangle[\boldsymbol{a}2]}
{\langle 1|\boldsymbol{a}|2]} =
\frac{\langle \boldsymbol{a}\boldsymbol{b}\rangle}{m}
+
\frac{\langle \boldsymbol{a}1\rangle
      \langle \boldsymbol{b}1\rangle[12]}
     {m\langle 1|\boldsymbol{a}|2]} , \label{eq:spin_structure_position_1}\\*
     & \frac{
\langle \boldsymbol{a}2\rangle[\boldsymbol{b}1]
+\langle \boldsymbol{b}2\rangle[\boldsymbol{a}1]}
{\langle 2|\boldsymbol{a}|1]} =
\frac{\langle \boldsymbol{a}\boldsymbol{b}\rangle}{m}
-
\frac{\langle \boldsymbol{a}2\rangle
      \langle \boldsymbol{b}2\rangle[12]}
     {m\langle 2|\boldsymbol{a}|1]} . \label{eq:spin_structure_position_2}
\end{align}
Using eq.~\eqref{eq:spin_structure_position_1} and eq.~\eqref{eq:spin_structure_position_2} in eq.~\eqref{eq:ym-four-point-negative_position_1} and eq.~\eqref{eq:ym-four-point-negative_position_2}, respectively, and then binomially expanding, we get
\begin{align}
     A[\Ba^s , 1^- , 2^+ , \Bb^s] &\nonumber= A[\Ba^0 , 1^- , 2^+ , \Bb^0] \,\left( \frac{\langle \boldsymbol{a b} \rangle}{m} \right)^{2s} \\*
    & \qquad- i \,\sum_{\ell=1}^{2s} \begin{pmatrix}
        2s \\
        \ell
    \end{pmatrix} m^{-2s} \frac{ \left(H_2^{(1)}\right)^{2-\ell} \,Q_2^{\ell-1}}{D_2} \,\langle \boldsymbol{a b} \rangle^{2s-\ell} \left( \langle \Ba 1 \rangle \langle \Bb 1 \rangle \right)^{\ell} , \\*
    A[\Ba^s , 1^+ , 2^- , \Bb^s] &\nonumber= A[\Ba^0 , 1^+ , 2^- , \Bb^0] \,\left( \frac{\langle \boldsymbol{a b} \rangle}{m} \right)^{2s} \\*
    & \qquad- i \,\sum_{\ell=1}^{2s} \begin{pmatrix}
        2s \\
        \ell
    \end{pmatrix} m^{-2s} \frac{ \left(H_2^{(2)}\right)^{2-\ell} \,Q_2^{\ell-1}}{D_2} \,\langle \boldsymbol{a b} \rangle^{2s-\ell} \left( \langle \Ba 2 \rangle \langle \Bb 2 \rangle \right)^{\ell} .
\end{align}

\section{BCFW Proof for Endpoint Cases: $j=n-1$ and $j=n$}\label{app_bcfw_proof_edge_cases}

We now discuss the endpoint cases in which the negative-helicity gluon is placed
at the right end of the colour ordering. For the base case in an induction proof via BCFW recursion relations, we start with the five-point amplitude $A[\Ba^s,1^+,2^+,3^-,\Bb^s]$ reported in ref.~\cite{Das:2026cae}. After algebraic manipulation \footnote{The spinor strings appearing in this amplitude in ref.~\cite{Das:2026cae} may be rewritten as
\begin{align*}
& [1|\Ba(1+2)(-\Bb)|3\rangle
=
[1|\Ba\slashed p_{12}
(-\slashed{\Bb})|3\rangle =
[1|\slashed p_{a1}(\slashed p_1+\slashed p_2)
\slashed p_{a123}|3\rangle
=
[1|(\slashed p_{a1}\slashed p_2+\tau_{a1})
\slashed p_{a123}|3\rangle ,
\\*
&[3|q\Ba|1]
=
-[1|\slashed p_{a1}\slashed p_{123}|3]
=
-[1|(\slashed p_{a1}\slashed p_2+\tau_{a1})|3] ,
\end{align*}
where $q=p_1+p_2+p_3$.}, we get:
\begin{align}
&A[\Ba^s,1^+,2^+,3^-,\Bb^s]
\nonumber\\*
&= 
A[\Ba^0,1^+,2^+,3^-,\Bb^0]
\left(\frac{\langle\boldsymbol{a b}\rangle}{m}\right)^{2s}
\nonumber\\*
&\quad
-i\sum_{x=1}^{2s}
\binom{2s}{x}m^{-2s}
\frac{
(-1)^x
\left(
[1|(\slashed p_{a1}\slashed p_2+\tau_{a1})
\slashed p_{a123}|3\rangle
\right)^{2-x}
\left(
[1|(\slashed p_{a1}\slashed p_2+\tau_{a1})|3]
\right)^{x-1}
}
{\tau_{a1}\tau_{a12}\langle12\rangle\langle23\rangle}
\nonumber\\*
&\hspace{3cm} \times
\langle\boldsymbol{a b}\rangle^{2s-x}
\left(
\langle\Ba3\rangle
\langle\Bb3\rangle
\right)^x .
\label{eq:endpoint_four_point_jn}
\end{align}
Therefore, this five-point amplitude agrees with the form in eq.~\eqref{eq_single_minus_position_n} for the single-minus amplitudes with $j=n$. Now, for the next step of the inductive proof, we use a $\langle 1,2 ]$ shift to calculate $A[\Ba^s,{1}^{+},{2}^{+},
\ldots,(n+1)^-,\Bb^s]$ assuming the $(n+2)$-point amplitude with $j=n$ follows the form in eq.~\eqref{eq_single_minus_position_n}. Under this shift,
\begin{align}
&A[\Ba^s,{1}^{+},{2}^{+},
\ldots,(n+1)^-,\Bb^s]
\nonumber\\*
&= \nonumber 
A[\Ba^s,\widehat{1}^{+}
\,|\,
\widehat{2}^{+},\ldots,(n+1)^-,\Bb^s] 
+
A[4^+,\ldots,(n+1)^-,\Bb^s,\Ba^s,
\widehat{1}^{+}
\,|\,
\widehat{2}^{+},3^+]\\*
&\qquad +
A[\Bb^s,\Ba^s,\widehat{1}^{+}
\,|\,
\widehat{2}^{+},\ldots,(n+1)^-] .
\end{align}
The second term drops out because of anti-MHV kinematics and the chosen shift.
The third term has the spin structure: $\left({\langle\boldsymbol{a b}\rangle}/{m}\right)^{2s}$.
\begin{flalign*}
    \text{In the first channel, } \tau_{a\widehat{1}}=0
\implies
z=\frac{\tau_{a1}}{\langle2|\Ba|1]} . \text{ Hence, }[\widehat{2}|
=
[2|+z[1| =
[1|\frac{(\slashed p_{a1}\slashed p_2+\tau_{a1})}
{\langle2|\Ba|1]} . &&
\end{flalign*}
Using this, we get:
\begin{align}
&A[\Ba^s,1^+,2^+,\ldots,(n+1)^-,
\Bb^s]
\nonumber\\*
&=  
A[\Ba^0,1^+,2^+,\ldots,(n+1)^-,
\Bb^0]
\left(\frac{\langle\boldsymbol{a b}\rangle}{m}\right)^{2s}
\nonumber\\*
&\quad
-i\sum_{x=1}^{2s}
\binom{2s}{x}m^{-2s}
\frac{
(-1)^x
\left(
[1|X_{1,n-1}\slashed p_{a1\cdots (n+1)}|n+1\rangle
\right)^{2-x}
[1|X_{1,n-1}|n+1]^{x-1}
}
{D_{(n+1)}}
\nonumber\\*
&\hspace{3cm} \times
\langle\boldsymbol{a b}\rangle^{2s-x}
\left(
\langle\Ba \,n+1 \rangle
\langle\Bb \,n+1 \rangle
\right)^x .
\label{eq:jn_endpoint_ansatz}
\end{align}
This completes the proof for the single-minus Compton amplitude in eq.~\eqref{eq_single_minus_position_n}.

Now that we have proved eq.~\eqref{eq_single_minus_position_n}, we present an inductive proof of eq.~\eqref{eq_single_minus_position_n-1} using BCFW recursion relations. For the base case of this inductive proof, we compute $A[\Ba^s,1^+,2^+,3^-,4^+,\Bb^s]$ using a $[3,4\rangle$ BCFW shift. Under this shift,
\begin{align}
&A[\Ba^s,1^+,2^+,\widehat{3}^{-},
\widehat{4}^{+},\Bb^s]
\nonumber\\*
&= 
A[\Ba^s,1^+,2^+,\widehat{3}^{-}
\,|\,
\widehat{4}^{+},\Bb^s]
+
A[\widehat{4}^{+},\Bb^s,\Ba^s,1^+ |\,
2^+,\widehat{3}^{-}]
+
A[\widehat{4}^{+},\Bb^s,\Ba^s
\,|\,
1^+,2^+,\widehat{3}^{-}] .
\end{align}
The last two terms have the spin structure
\[
\left(\frac{\langle\boldsymbol{a b}\rangle}{m}\right)^{2s},
\]
so they reconstruct the scalar amplitude multiplied by this factor. The first
channel gives the nontrivial spin-dependent contribution.

{\allowdisplaybreaks
\begin{align}
&A[\Ba^s,1^+,2^+,\widehat{3}^{-}
\,|\,
\widehat{4}^{+},\Bb^s]
\nonumber\\*
&= 
A[\Ba^s,1^+,2^+,\widehat{3}^{-},
\widehat{\boldsymbol P}^{s}]
\frac{i}{\tau_{a123}}
A[-\widehat{\boldsymbol P}^{s},\widehat{4}^{+},
\Bb^s]
\nonumber\\
&= 
\Bigg[
A[\Ba^0,1^+,2^+,\widehat{3}^{-},
\widehat{\boldsymbol P}^{0}]
\left(
\frac{\langle\Ba\widehat{\boldsymbol P}^{I}\rangle}{m}
\right)^{2s}
\nonumber\\*
&\qquad
-i\sum_{x=1}^{2s}
\binom{2s}{x}m^{-2s}
\frac{
(-1)^x
\left(
[1|(\slashed p_{a1}\slashed p_2+\tau_{a1})
\slashed p_{a123}|\widehat{3}\rangle
\right)^{2-x}
}
{\tau_{a1}\tau_{a12}\langle12\rangle\langle2\widehat{3}\rangle}
\nonumber\\*
&\quad\times
\left(
[1|(\slashed p_{a1}\slashed p_2+\tau_{a1})|\widehat{3}]
\right)^{x-1}
\langle\Ba\widehat{\boldsymbol P}^{I}\rangle^{2s-x}
\left(
\langle\Ba3\rangle
\langle\widehat{\boldsymbol P}^{I}3\rangle
\right)^x
\Bigg] \frac{i}{\tau_{a123}}
\,i\,\frac{\langle3|-\widehat{\boldsymbol P}|4]}
{\langle34\rangle}
\left(
\frac{\langle-\widehat{\boldsymbol P}_{I}\Bb\rangle}{m}
\right)^{2s}
\nonumber\\
&=  
A[\Ba^0,1^+,2^+,\widehat{3}^{-}
\,|\,
\widehat{4}^{+},\Bb^0]
\left(
\frac{\langle\boldsymbol{a b}\rangle}{m}
\right)^{2s}
\nonumber\\*
&\quad
-i\sum_{x=1}^{2s}
\binom{2s}{x}m^{-2s}
\frac{
\left(
[1|X_{1,1}\slashed p_{a123}|3\rangle
\langle3|\slashed p_{a123}|4]
\right)^{2-x}
[1|X_{1,2}|4]^{x-1}
}
{D_4} \,
\langle\boldsymbol{a b}\rangle^{2s-x}
\left(
\langle\Ba3\rangle
\langle\Bb3\rangle
\right)^x .
\label{eq:endpoint_jnminusone_five_point_channel_full}
\end{align}}
Combining this with the other two channels, which contribute only to the scalar
part, we get
\begin{align}
&A[\Ba^s,1^+,2^+,3^-,4^+,\Bb^s]
\nonumber\\*
&= 
A[\Ba^0,1^+,2^+,3^-,4^+,\Bb^0]
\left(
\frac{\langle\boldsymbol{a b}\rangle}{m}
\right)^{2s}
\nonumber\\*
&\quad
-i\sum_{x=1}^{2s}
\binom{2s}{x}m^{-2s}
\frac{
\left(
[1|X_{1,1}\slashed p_{a123}|3\rangle
\langle3|\slashed p_{a123}|4]
\right)^{2-x}
[1|X_{1,2}|4]^{x-1}
}
{D_4} 
\langle\boldsymbol{a b}\rangle^{2s-x}
\left(
\langle\Ba3\rangle
\langle\Bb3\rangle
\right)^x .
\label{eq:endpoint_jnminusone_five_point_full}
\end{align}
Now, for the next step, we can again use $\langle 1,2 ]$ shift to complete the inductive proof as in the previous case discussed in this appendix. One can also use $[n-1,n\rangle$ shift to prove eq.~\eqref{eq_single_minus_position_n-1} just as we do in eq.~\eqref{eq:endpoint_jnminusone_five_point_channel_full}, but for $(n+2)$-point Compton amplitudes.

\section{BCJ Minimal-Basis Expansion for Compton Amplitudes}\label{app_BCJ}

By extending the results in refs.~\cite{Chen:2011jxa,Naculich:2014naa,Johansson:2015oia} to Compton amplitudes, we can express $A[\Ba,\gamma,1,\delta,\Bb]$ in the minimal BCJ basis.
\begin{equation}
 A(a,\gamma,1,\delta,b)
 =
 \sum_{\rho\in \cP(\gamma;\delta)}
 D^\rho_{\gamma,\delta}\,
 A(a,1,\rho,b),
 \label{eq:MassiveBCJ}
\end{equation}
where
\begin{equation}
 \cP(\gamma;\delta)
 \equiv
 P\big(\{\gamma\}\cup O\{\delta\}\big) ;
 \label{eq:Pdef}
\end{equation}
\begin{equation}
 D^\rho_{\gamma,\delta}
 =
 \begin{cases}
 \displaystyle
 \prod_{k=1}^{|\gamma|}
 \frac{
 F^{\gamma,\delta}(1,\rho,b\mid k)
 }{
 \tau_{a\gamma_1\cdots\gamma_k}
 } ,
 &
 \rho\in P\big(\{\gamma\}\cup O\{\delta\}\big),
 \\[1.4em]
 0 ,
 &
 \text{otherwise} ;
 \end{cases}
 \label{eq:Ddef}
\end{equation}
\begin{align}
 F^{\gamma,\delta}(1,\rho,b\mid k)
 &=
 \begin{cases}
 \displaystyle
 \sum_{\substack{J\\ \xi_J>\xi_{\gamma_k}}}
 G(\gamma_k,J),
 &
 \xi_{\gamma_{k-1}}<\xi_{\gamma_k},
 \\[0.9em]
 \displaystyle
 -\sum_{\substack{J\\ \xi_J<\xi_{\gamma_k}}}
 G(\gamma_k,J),
 &
 \xi_{\gamma_{k-1}}>\xi_{\gamma_k},
 \end{cases}\nonumber\\*[0.6ex]
&\quad +
 \begin{cases}
 \tau_{a\gamma_1\cdots\gamma_k},
 &
 \xi_{\gamma_{k-1}}<\xi_{\gamma_k}<\xi_{\gamma_{k+1}},
 \\[0.4em]
 -\tau_{a\gamma_1\cdots\gamma_k},
 &
 \xi_{\gamma_{k-1}}>\xi_{\gamma_k}>\xi_{\gamma_{k+1}},
 \\[0.4em]
 0,
 &
 \text{otherwise} ;
 \end{cases}
 \label{eq:Fdef}
\end{align}
\begin{equation}
 G(\gamma_k,\gamma_j)
 =
 \begin{cases}
 s_{\gamma_k\gamma_j}, & k<j ,\\
 0, & k\geq j ,
 \end{cases}
 \qquad
 {G}(\gamma_k,\delta_j)
=
\begin{cases}
s_{\gamma_k \delta_j}, & j \leq t ,\\
\tau_{\gamma_k \delta_j}, & j=t+1 ;
\end{cases}
 \label{eq:Gdef}
\end{equation}
where $\gamma = (\gamma_1, \ldots, \gamma_r)\ , \ \delta = (\delta_1, \ldots, \delta_t) \ , \ \delta_0 \equiv 1 \ , \ \delta_{t+1}=b$. $\xi_i$ denotes the position of leg $i$ in $(1,\rho,b)$ with $\xi_{\gamma_0} = \infty$ and $\xi_{\gamma_{r+1}} = 0$. The index $J$ runs over $\{\gamma_1,\ldots,\gamma_r,\delta_0,\ldots,\delta_{t+1}\}$.

\section{Exponential Representation of Single-Minus GR Compton Amplitude}\label{App_exp_rep_single_minus_GR}

We construct an exponential representation of a specified finite-spin,
leading-soft HPET multipole projection. The finite-spin algebraic
identities below are exact. 

Let us set $J=2N+1\ $ and $\omega=e^{2\pi i/J} \ $. For commuting $\sA,\sB$, the following finite-degree identity is exact:
\begin{equation}
 \sA^{N_\cL}\sB^{N_\cR}
 =
 \frac{1}{J\binom N{N_\cR}}
 \sum_{\varrho=0}^{J-1}
 \omega^{-\varrho \, N_\cR}(\sA+\omega^\varrho \sB)^N .
 \label{eq:root-filter}
\end{equation}
The relation in eq.~\eqref{eq:root-filter} holds because in
\[\frac{1}{J}
 \sum_{\varrho =0}^{J-1}
 \omega^{-\varrho N_\cR}(\sA+\omega^\varrho \sB)^N = \sum_{r=0}^{N}
 \binom Nr \sA^{N-r}\sB^r
 \left[
 \frac{1}{J}\sum_{\varrho =0}^{J-1}
 \omega^{\varrho (r-N_\cR)}
 \right] , \]
the expression in square brackets selects only $r=N_\cR$. Now we define
\begin{equation}
 \lambda_\varrho =\frac{1}{1+\omega^\varrho },
 \qquad
 \varpi_\varrho =
 \frac{\omega^{-\varrho N_\cR}(1+\omega^\varrho )^N}
 {J\binom N{N_\cR}} ,
 \label{eq:auxiliary-weights}
\end{equation}
\begin{flalign*}
    \text{where $1+\omega^\varrho \neq0$ as $J$ is odd, and } \sum_{\varrho =0}^{J-1}\varpi_\varrho =1. &&
\end{flalign*}
Now, setting $\sA=X+c \, Y$ and $\sB=X+f \, Y$ in \eqref{eq:root-filter} gives
\begin{equation}
 (X+c \, Y)^{N_\cL}(X+f \, Y)^{N_\cR} =
 \sum_{\varrho =0}^{J-1}\varpi_\varrho 
 \left[
 X+\{\lambda_\varrho \, c+(1-\lambda_\varrho )\, f\}Y
 \right]^N.
 \label{eq:polarized-spin-input}
\end{equation}
Thus, we ensure that every term has the total gravitational spin degree $N$
before the multipole projection is applied. Now, we introduce the exponential kernel
\begin{equation}
 \mathscr{E}_{N_\cL,N_\cR}(u,v)
 =
 \sum_{\varrho =0}^{J-1}\varpi_\varrho 
 \exp\!\left[
 \lambda_\varrho \, u+(1-\lambda_\varrho ) \, v
 \right] ,
 \label{eq:exponential-kernel}
\end{equation}
such that its Taylor coefficients through total degree $N$ satisfy
\[\left[
 \mathscr E_{N_\cL,N_\cR}(u,v)
 \right]_{\leq N}
 =
 \sum_{\ell=0}^{N_\cL}
 \sum_{r=0}^{N_\cR}
 \binom{N_\cL}{\ell}
 \binom{N_\cR}{r}
 \frac{(N-\ell-r)!}{N!}
 u^\ell v^r .\]
Combining this with \eqref{eq:finite-generating-relation}, and then using the amplitude in eq.~\eqref{eq_single_minus_graviton_Compton}, yields the on-shell HPET single-minus graviton Compton amplitude in eq.~\eqref{eq_single_minus_GR_Compton_HPET}.


\bibliographystyle{JHEP}
\bibliography{Single_Minus_Comptons}

\end{document}